\documentclass[lettersize,journal]{IEEEtran}
\usepackage{cite}
\usepackage{float}
\usepackage{flafter}
\usepackage{graphicx}
\usepackage{amsmath}
\usepackage{amssymb}
\usepackage{array}
\usepackage{tabularx}
\usepackage{mathrsfs}
\usepackage{diagbox}
\usepackage{pbox}
\usepackage[caption=false,font=footnotesize]{subfig}
\usepackage{capt-of}
\usepackage{multirow}
\usepackage{booktabs}
\usepackage{xcolor}
\usepackage{colortbl}
\usepackage{hhline}
\usepackage{pifont}
\usepackage{tikz}
\usepackage[most]{tcolorbox}
\usetikzlibrary{calc, arrows.meta, backgrounds, fit, positioning}
\usepackage{threeparttable}
\usepackage{algorithm}
\usepackage{algorithmic}
\usepackage{xspace}
\usepackage[colorlinks=true,linkcolor=blue,citecolor=black,urlcolor=blue]{hyperref}

\newcommand{\Description}[2]{}

\newcommand{\ours}{\textnormal{\texttt{SURaM}}\xspace}

\colorlet{bestbg}{cyan!40!blue!20}
\colorlet{secondbg}{orange!30!red!12}

\definecolor{heliosorange}{HTML}{E8891C}
\definecolor{heliosgold}{HTML}{F2B84B}
\definecolor{coolblue}{HTML}{5F8FA8}
\definecolor{nnblue}{HTML}{70acc8}
\definecolor{nehfblue}{HTML}{386cb0}
\definecolor{densityplum}{HTML}{8e6b9e}
\definecolor{brdfgreen}{HTML}{7cb342}
\definecolor{incidentorange}{HTML}{e97132}
\definecolor{intersectblue}{HTML}{156082}
\definecolor{outgoingred}{HTML}{C44536}
\definecolor{renderingyellow}{HTML}{fff0c4}
\definecolor{softGray}{HTML}{e0e0e0}

\usepackage[textsize=tiny,textwidth=0.6in]{todonotes}
\newcommand{\allnotes}[1]{}
\renewcommand{\allnotes}[1]{#1} 

\newcommand{\pg}{\noindent\textbf}
\newtcolorbox{statementbox}[1]{
  enhanced,
  colback=gray!5,
  colframe=gray!45,
  colbacktitle=gray!32,
  coltitle=black,
  fonttitle=\small\bfseries,
  fontupper=\small,
  title={#1},
  arc=2mm,
  outer arc=2mm,
  boxrule=0.6pt,
  titlerule=0pt,
  left=5pt,
  right=5pt,
  top=3pt,
  bottom=3pt,
  toptitle=2pt,
  bottomtitle=2pt,
  before skip=4pt,
  after skip=4pt
}

\begin{document}
\title{SURaM: Simultaneous Urban and Radio Mapping with Commodity Smartphones}
\author{Haifeng~Jia,
Daqian~Ding,
Tianxin~Wang,~\IEEEmembership{Member, IEEE}, Jianing~Huang, Xingyuan~Ding, Jishan~Ge,\\
Yibo~Pi,~\IEEEmembership{Member, IEEE}, Cailian~Chen,~\IEEEmembership{Senior Member, IEEE}, and
Mahesh~Marina,~\IEEEmembership{Fellow, IEEE}%
\thanks{\raggedright Haifeng Jia, Jianing Huang, Xingyuan Ding, Jishan Ge, and Yibo Pi are with the Global College, Shanghai Jiao Tong University, Shanghai, China (email: \{ethanjia, hjn2003, greatooo, jishan.ge, yibo.pi\}@sjtu.edu.cn).} 
\thanks{Daqian Ding is with The University of Hong Kong, Hong Kong (email: daqianding@connect.hku.hk).}
\thanks{Cailian Chen is with the School of Automation and Intelligent
Sensing and also
with the Key Laboratory of System Control and Information Processing, Ministry of Education of China, Shanghai Jiao Tong University, Shanghai, China (email: cailianchen@sjtu.edu.cn).}
\thanks{Tianxin Wang and Mahesh Marina are with the University of Edinburgh, UK (email: \{tianxin.wang, Mahesh\}@ed.ac.uk).}}
\maketitle
\begin{figure}[!t]
  \centering
  \includegraphics[width=\columnwidth]{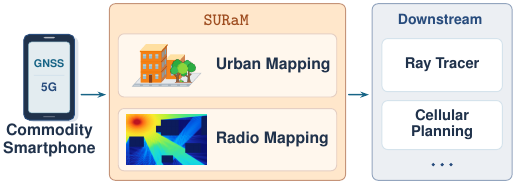}
  \caption{\textbf{Overview.} \ours uses smartphone GNSS and 5G measurements to map urban structure and predict cellular radio maps. The two outputs support downstream applications such as ray tracing and cellular planning.}
  \label{fig:teaser}
\end{figure}
\begin{abstract}
Wireless deployment planning and analysis rely on complementary 3D urban maps and cellular radio maps, yet constructing both typically requires separate data sources.
Jointly mapping both at scale demands panoramic outdoor reconstruction alongside faithful, differentiable \emph{relighting} under unseen base station (BS) configurations.
However, existing 3D urban mapping methods often overlook tree canopies and cannot predict cellular coverage, whereas most radio mapping methods depend on prescribed 3D geospatial models or entangle sources with the environment, failing under unseen BSs.
In this work, we present \ours, a neural framework for simultaneous 3D urban and cellular radio mapping using cellular and global navigation satellite system (GNSS) measurements from commodity smartphones.
\ours pairs a hybrid environment of surface manifolds and volumetric density with editable BSs.
It uses scalable differentiable rendering via dynamic tiling and joint frequency-aware inverse rendering across both modalities.
Across five campus scenes spanning 1.15\,km$^2$, \ours improves geometry accuracy by nearly 20\% and reduces radio signal prediction error under relighting by up to 62\% over state-of-the-art (SOTA) baselines.
While maintaining comparable accuracy to SOTA, \ours uses 5--10$\times$ fewer parameters per square meter, demonstrating superior scaling efficiency.
In network planning case studies, \ours achieves higher predicted deployment scores than SOTA planning baselines within 10 minutes, highlighting its practical merits for downstream applications.
We plan to open-source \ours later on GitHub.
\end{abstract}


\section{Introduction}
\label{sec:intro}
Cellular deployment decisions are costly to get wrong and difficult to evaluate before implementation.
An offline model lets operators assess candidate base station (BS) placements, antenna orientations, and other settings without disrupting the live network~\cite{belgiovine2025better,kamari2023mmsv,ma2024automs,lee2025autobs,chen2025model}.
Two complementary maps support this analysis.
A \emph{3D urban map} captures the buildings and tree canopies that shape propagation and provides geometry for tasks such as ray tracing.
A \emph{cellular radio map} predicts received power across the site under a candidate BS configuration, helping operators identify coverage gaps and assess interference.
Constructing both maps at scale typically requires separate sources of data, such as LiDAR surveys or existing city models for urban geometry and dedicated RF drive tests for radio coverage.
As users move through an area, commodity smartphones can record signal strengths from both global navigation satellite system (GNSS) satellites and cellular networks, providing a common source of observations for simultaneous urban and radio mapping.

However, bringing urban and radio mapping together at scale, particularly in outdoor environments, requires three capabilities. First, \textbf{relightability} requires a representation that supports urban geometry queries and separates reusable environmental properties from editable BSs, while capturing radio reflections from building surfaces and signal attenuation through tree canopies. We call the ability to predict radio responses after changing BS parameters \emph{relighting}. Second, \textbf{scalability} requires the representation to retain high-fidelity geometry and propagation detail as the mapped area grows, following how signals physically propagate across the environment~\cite{wang2026city}. Third, \textbf{panoramic coverage} calls for reconstruction across a broad urban area, including regions weakly observed by existing BSs. Recovering these structures improves the urban map and provides geometry for radio prediction under new BS configurations across the mapped area.

\begin{figure}[!t]
  \centering
  \includegraphics[height=0.305\columnwidth]{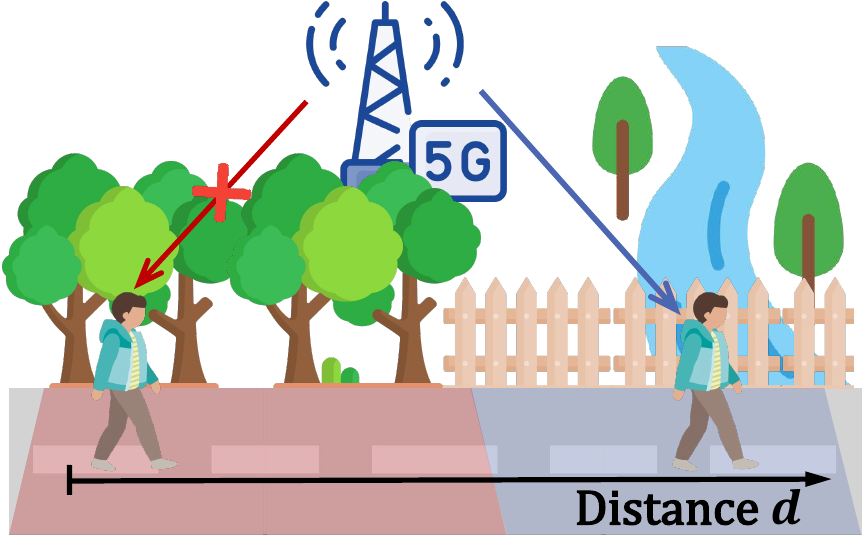}%
  \hspace{0.5em}%
  \includegraphics[height=0.305\columnwidth,trim=0 9bp 0 0,clip]{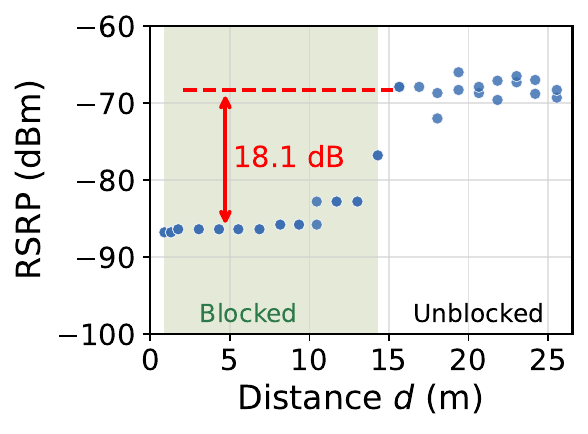}
  \caption{\textbf{Tree Modeling Matters.} Tree blockage along the road severely attenuates the signal by around 18.1~dB.}
  \label{fig:corridor-motivation}
  \Description{A road layout and RSRP measurements illustrate attenuation along a path obstructed by trees.}{}
\end{figure}

A capability gap remains between existing approaches and simultaneous urban and radio mapping. GNSS-based urban reconstruction recovers geometry from satellite signals~\cite{jia2024neural,jia2026surfnehf}, but its geometric output alone does not capture the propagation responses needed to predict radio maps under different BS configurations; existing urban mapping approaches also often overlook tree canopies. Conversely, some radio mapping approaches rely on a prescribed urban model as input, as in conventional ray tracing~\cite{sionna,an2025radiotwin,testolina2024boston}. Others learn radio fields from measurements using neural radiance fields or 3D Gaussian Splatting~\cite{zhao2023nerf2,wen2025neural,yang2026gsrf,bjorndahl2026beammix}, but may struggle to generalize to previously unseen transmitter locations. Thus, existing approaches have yet to jointly deliver accurate urban reconstruction and radio prediction under new BS configurations.

Motivated by this gap, we present \ours, a system for simultaneous urban and radio mapping in outdoor environments. As shown in Fig.~\ref{fig:teaser}, \ours adopts a hybrid representation in which neural components encode geometry and material interactions, while explicit components retain editable BS states. The recovered geometry yields an urban map of buildings and canopies. Together with the learned material responses and BS states, it instantiates a renderer that maps receiver conditions to cellular received power. Our key insight is that the representation, renderer, and reconstruction process must be designed jointly.

Guided by this insight, \ours produces both maps through three coordinated designs.
First, we represent the environment with neural height fields (NeHF), volumetric density fields, and spatially varying bidirectional scattering distribution functions (BSDFs), while retaining BS parameters as explicit, editable components. An alignment regularizer matches the occupied extents of the surface and density fields, unifying them into a composite depiction of solid surfaces and penetrable structures.
Second, we introduce dynamic tiling. Each tile denotes an independently parameterized spatial block. The representations of all tiles traversed by propagation paths jointly instantiate a fully differentiable renderer, allowing representation capacity to grow without diluting the capacity of existing tiles.
Finally, we reconstruct the environment through inverse rendering by combining cellular measurements with GNSS satellite signals, whose spatial coverage and diverse incident directions provide complementary observations for urban reconstruction. A frequency-aware material representation accounts for distinct propagation interactions across GNSS and 5G NR bands over a common geometry. Two-dimensional building and canopy masks provide spatial priors for reconstructing the urban environment.

We evaluate \ours using six months of measurements from five operational campus scenes spanning 1.15\,km$^2$. \ours achieves 88.72\% voxel balanced accuracy and improves geometry accuracy over SurfNeHF by 8.1 to 19.3 percentage points. It achieves 4.12\,dB error under receiver interpolation and 5.95\,dB under held-out BS relighting with prefitted source parameters. The relighting error is 28.7\% lower than RFDT w/~GNSS and 61.9\% lower than MoRE. At comparable interpolation error, \ours uses one-fifth to one-tenth the parameters per square meter of MoRE and PMNet. In two downstream planning use cases, \ours reaches the highest predicted deployment score within 10 minutes and raises mean predicted SINR by 3--4\,dB. We plan to open-source \ours later on GitHub.

In summary, we make the following contributions.
\begin{itemize}
  \item We formulate simultaneous urban and radio mapping with a hybrid representation that combines a neural environment with explicit, editable BSs, and use fully differentiable rendering via dynamic tiling to scale representation capacity without diluting existing tiles.

  \item We reconstruct the hybrid environment from cellular and GNSS measurements through inverse rendering without predefined 3D models, while the panoramic coverage of GNSS provides geometric supervision beyond current cellular observations for both urban and radio mapping.

  \item We evaluate both mapping outputs across five campus scenes spanning 1.15\,km$^2$. \ours improves geometry accuracy by nearly 20\% and cuts relighting prediction error by up to 62\% over SOTA baselines, uses 5--10$\times$ fewer parameters per square meter at comparable accuracy, and outperforms SOTA planning baselines within 10 minutes.
\end{itemize}
\section{Background and Motivation}
\label{sec:related}

\subsection{Context for Urban and Radio Mapping}
\label{subsec:mapping-background}

\pg{Standards-Compliant Measurement Setting.}
To remain compatible with operational networks, our setting uses only measurements exposed by standards-compliant commodity smartphones. These phones provide receiver locations, 5G NR reference signal received power (RSRP)~\cite{3gpp38133}, and per-satellite GNSS carrier-to-noise density ratios ($C/N_0$). Standard interfaces generally do not expose fine-grained channel state information (CSI) or channel impulse responses (CIRs). This signal-strength granularity and the limited source positions and incident directions of fixed BSs constrain the environmental information available for reconstruction. GNSS observations supplement the cellular measurements by probing the environment from additional directions~\cite{jia2024neural,jia2026surfnehf}.

\pg{Foliage in Urban Mapping.}
Outdoor mapping requires the geometry of both buildings and tree canopies. Tree canopy height and extent determine where a propagation path enters and exits foliage, which can substantially affect link quality. Fig.~\ref{fig:corridor-motivation} illustrates this need through 18.1\,dB of tree-induced attenuation along a measured road. Recovering canopy geometry yields part of the urban map and provides the spatial extent needed to model volumetric penetration in cellular prediction.

\begin{figure*}[!t]
  \centering
  \includegraphics[width=\textwidth]{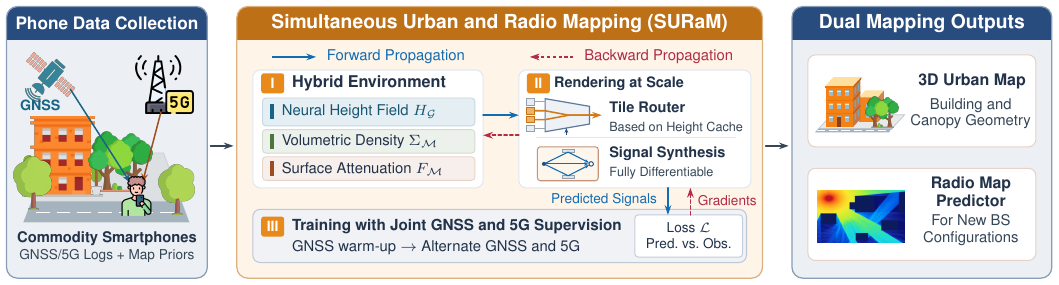}
  \caption{\textbf{\ours Framework.} Both mapping outputs use the same recovered height field. Solid blue arrows follow the hybrid environment through dynamic tiling to the signal loss, and dashed red arrows show gradients returning through the same modules. The coverage thumbnail is schematic.}
  \label{fig:framework}
\end{figure*}

\pg{Downstream Applications.}
The urban map provides building and canopy geometry for downstream tasks such as ray tracing. Cellular deployment planning determines BS placements and antenna orientations, including azimuth and tilt, to balance coverage and interference across a target area. Operators need to evaluate coverage under new BS configurations using reference signal metrics, including RSRP and signal-to-interference-plus-noise ratio (SINR)~\cite{fiandrino2022uncovering,k2024unveiling}. This demands what-if analysis before applying changes to real networks. \ours supports this process by reusing the recovered environment for coverage predictions under new BS configurations and providing gradients for deployment optimization.

\subsection{Challenges}
\label{subsec:challenges}

In practice, producing both maps from smartphone measurements poses three fundamental technical challenges.

\pg{Representing Heterogeneous Urban Propagation \textbf{(C1)}.}
In typical cellular scenarios, a representation for urban and radio mapping must satisfy two coupled requirements. First, it must recover building and canopy geometry and describe heterogeneous outdoor propagation through surface interactions at solid structures and density-based volumetric penetration through media such as foliage. Surface representations preserve sharp interaction boundaries, and volumetric fields capture cumulative attenuation. Reconciling these two forms of propagation within one rendering representation is nontrivial. Second, the representation must remain relightable under new BS placements and orientations. The challenge is to find a representation that jointly supports urban geometry recovery, composite propagation, and relighting.

\pg{Retaining Rendering Fidelity at Scale \textbf{(C2)}.}
Scaling a neural representation over a growing outdoor area requires its representation capacity to grow without losing fine-grained geometry and material detail. A monolithic model with fixed capacity must absorb increasing environmental variation, which can reduce fidelity as the represented area expands. A natural direction is spatial tiling, where each tile maintains independent representation parameters and new tiles can be added as the area grows. Yet this decomposition is not trivial because cellular propagation paths can span multiple tiles. Treating tiles as isolated predictors and combining their outputs through neural weights~\cite{wang2026city} cannot preserve propagation physics along a complete path. Successful scaling must therefore preserve both rendering physics and fidelity as new tiles are introduced. The challenge is to expand representation capacity through spatial tiles without breaking the physical coherence of complete propagation paths across the represented area.

\pg{Extending Urban Reconstruction Coverage \textbf{(C3)}.}
Finally, with a representation and renderer, the environment must be reconstructed from signal-strength measurements. Scalar received signal strength indicator (RSSI) measurements cannot distinguish propagation paths because they lack the temporal, spatial, and spectral resolution available in fine-grained CSI and CIR. Fully differentiable inverse rendering must therefore recover environment and BS parameters from these coarse observations. Fixed cellular BSs further constrain reconstruction by probing the environment from limited source locations and incident directions. Thus, certain regions contribute only weakly to received power, leaving their representation parameters underconstrained~\cite{jia2024neural}. Urban mapping therefore benefits from observations over a wider spatial extent and from additional incident directions. Recovering structures in weakly observed regions also supplies geometry for predicting cellular propagation under other BS configurations. The challenge is to use complementary GNSS and cellular observations to extend urban reconstruction while accounting for their different propagation responses.

\subsection{Related Work}
\label{subsec:prior-limitations}

\pg{3D Urban Mapping.}
Remote-sensing methods combine satellite imagery and LiDAR for building extraction~\cite{sohn2007fusion}. Digital city models and street-view imagery provide complementary spatial context for studying urban radio propagation~\cite{testolina2024boston,kamari2023mmsv}. A separate line of work reconstructs urban geometry from satellite signal strength and sky visibility, including methods that learn a continuous representation of the recovered scene~\cite{irish2014mapping,rodrigues_extracting_2019,zhao2024crowdsourced,jia2026surfnehf}. \ours recovers buildings and canopies from GNSS and cellular measurements with 2D occupancy priors and uses the recovered geometry in cellular prediction.

\pg{Radar-Based 3D Scene Reconstruction.}
Radar sensing uses reflections to image hidden objects and reconstruct shapes from mmWave point clouds~\cite{dodds_rflect_2024,hussein_rfconstruct_2025}. Recent implicit representations learn surfaces from both direct and reflected radar paths~\cite{lu_geraf_2025,lu_seeing_2026}. These methods exploit the spatial information encoded in propagation. \ours addresses campus-scale mapping using the aggregate signal strengths available on commodity phones.

\pg{Radio Map Prediction.}
Geography-conditioned models predict path loss from scene and transmitter information, using inputs such as elevation maps, geographic features, and sparse measurements~\cite{levie2021radiounet,lee2024scalable,saeizadeh2026airmap,li2024geo2sigmap,li2025generalized}. The same approach supports throughput and multiband prediction~\cite{lin2025geo2commap,jiang2025unirm}, and conditional diffusion learns to generate spatial coverage maps~\cite{park2026diffusion}. Neural radiance fields encode continuous radio fields, with MoRE extending this paradigm to city scale through a mixture of experts~\cite{zhao2023nerf2,basu2024specnerf,lu2024newrf,zhang2026onetwin,wang2026city}. Physics-guided models incorporate scene geometry or direct propagation into the learned field~\cite{yang2026generalizable,amballa2026can}. 3D Gaussian Splatting represents radio fields with Gaussian primitives for efficient synthesis~\cite{yang2026gsrf,yang2026rxgs,bjorndahl2026beammix,wen2025neural}. Other work studies cross-band prediction and measurements collected in motion~\cite{zhao2025frequency,bian2025one}.

\pg{Fully Differentiable RF Ray Tracing.}
Radio frequency ray tracing explicitly parameterizes geometry, materials, and radio sources and evaluates physically valid propagation paths to synthesize channel responses~\cite{friis1946note,wirelessinsite,sionna}. Differentiable formulations fit propagation parameters to measured channels, and fully differentiable tracing extends gradient-based fitting to geometry and source parameters~\cite{hoydis2024learning,ruah2024calibrating,chen2026rfdt}. RF methods have incorporated visual priors and learned propagation components from data~\cite{chen2024rfcanvas,an2026taming,chen2025radio,orekondy2023winert}, supporting applications in scene calibration, site-specific prediction, cross-band material fitting, and localization~\cite{zhang2024wisegrt,ying2026site,an2025radiotwin,han2026rayloc}. The urban geometry recovered by \ours can serve as scene input to a downstream ray tracer.

\begin{figure}[!t]
  \centering
  \includegraphics[width=0.86\linewidth,keepaspectratio]{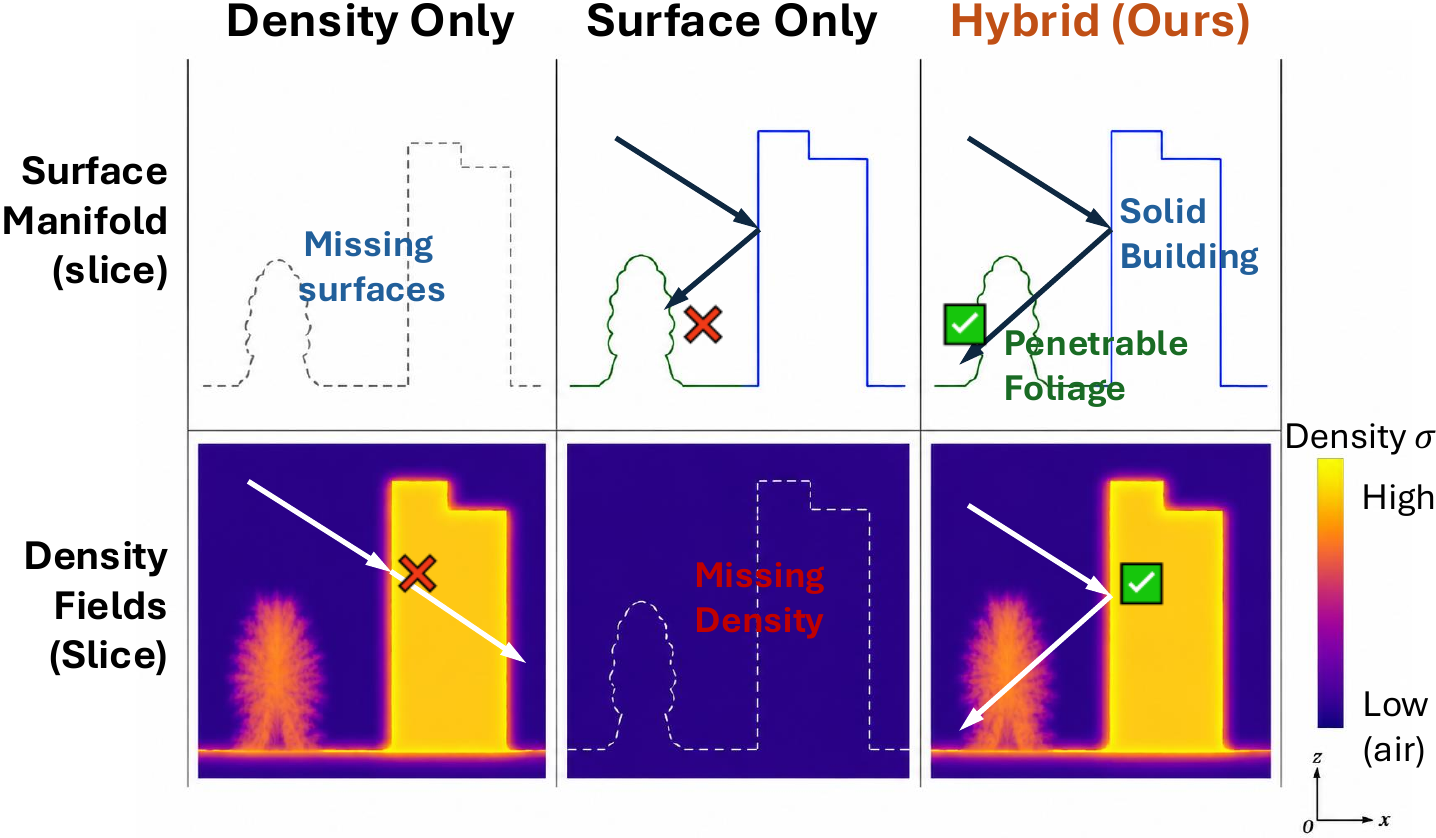}
  \caption{\textbf{Hybrid Field Representation.} The surface field provides interaction geometry and the scene-wide density field models distributed attenuation. Buildings and canopies illustrate the complementary roles of the two fields.}
  \label{fig:hybrid-field-motivation}
  \Description{Cross-section comparison of volumetric NeRF, a surface-only neural height field, and the hybrid representation. The hybrid pairs explicit surfaces with a scene-wide density field.}{}
\end{figure}

\pg{Wireless Network Planning.}
Network planning optimizes BS placement, antenna orientation, and other network parameters to balance coverage, interference, and load~\cite{tao2026intelligent,taus2026optimal}. Search methods use reinforcement learning, simulated annealing, and Monte Carlo tree search to evaluate candidate configurations~\cite{lee2025autobs,wang2023cellular,ma2024automs,eller2025safe}. Scene-based propagation models also support airborne BS placement~\cite{belgiovine2025better}. Measurements from operational networks document the deployment settings and service requirements that shape planning~\cite{fiandrino2022uncovering,k2024unveiling}. \ours supports planning through repeated coverage queries and BS-parameter gradients over a fixed reconstructed site.
\section{\ours Design}
\label{sec:overview}

\begin{figure*}[!t]
  \centering
  \edef\tilefigureheight{\the\dimexpr0.170\textwidth\relax}
  \begin{minipage}[t]{0.60\textwidth}
    \vspace*{0pt}
    \centering
    \includegraphics[height=\tilefigureheight]{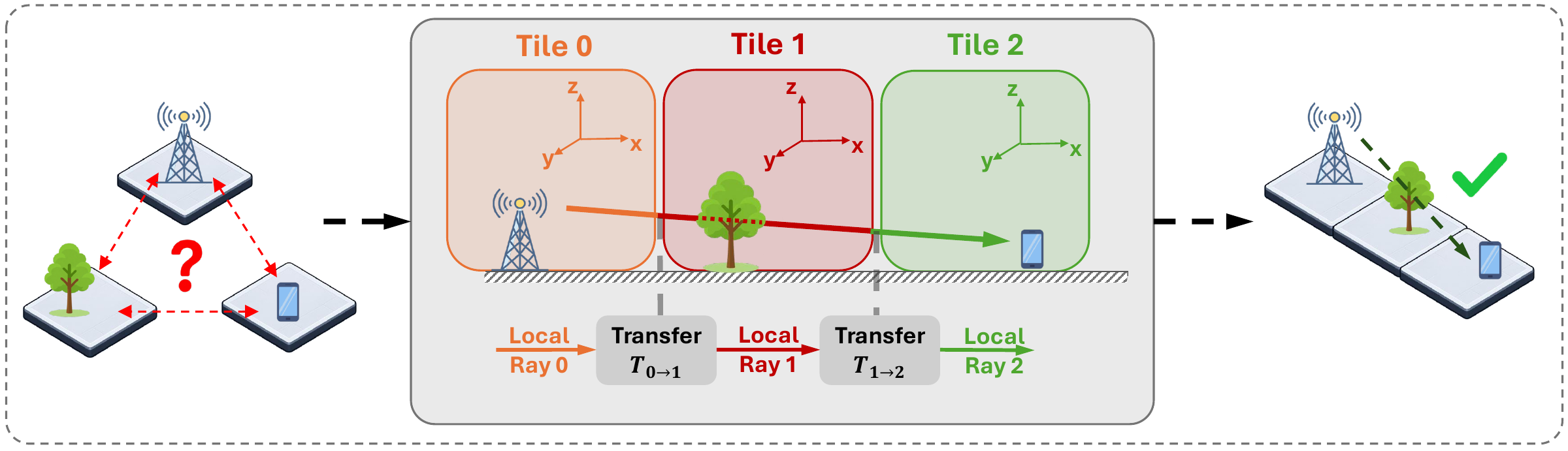}
    \captionof{figure}{\textbf{Tile Loading along Radio Paths.} Receiver batches select tiles for loading. Rendering preserves the order of surface and volumetric interactions as radio paths cross tile boundaries.}
    \label{fig:cross-tile-rendering}
  \end{minipage}
  \hfill
  \begin{minipage}[t]{0.36\textwidth}
    \vspace*{0pt}
    \centering
    \includegraphics[height=\tilefigureheight]{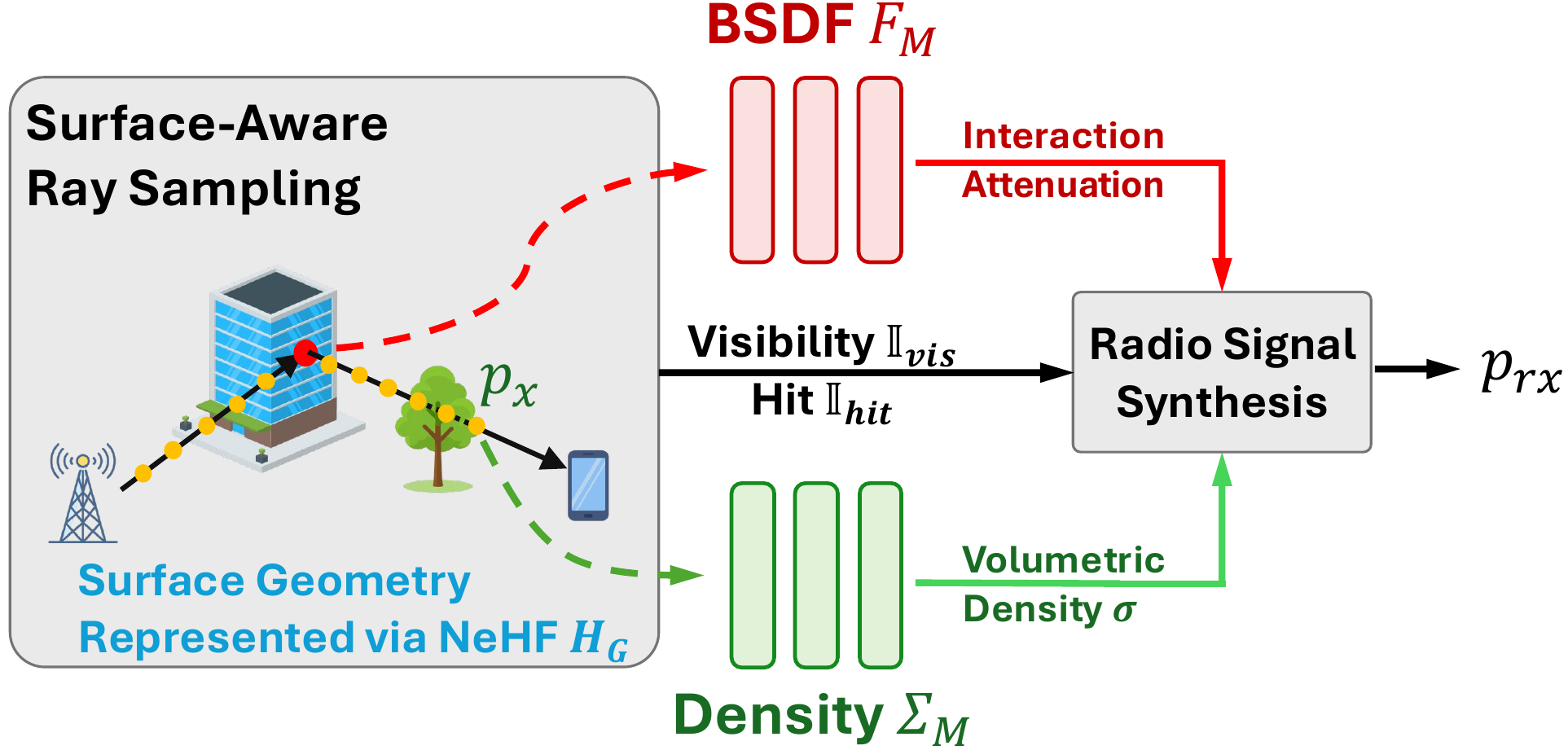}
    \captionof{figure}{\textbf{Forward Radio Rendering.} Visibility, surface response, and attenuation determine received power.}
    \label{fig:surface-aware-rendering}
  \end{minipage}
  \Description{Tile loading preserves complete paths across independently represented regions. Radio signal synthesis combines the recovered paths with visibility, interaction attenuation, and volumetric density to compute received power.}{}
\end{figure*}

\subsection{System Overview}
\label{subsec:method-overview}

At a given carrier frequency, \ours renders received power $P_{\mathrm{rx}}$ for a receiver position $\mathbf{x}_{\mathrm{rx}}$ using a parameterized radio renderer
\begin{equation}
  \mathcal{R}_{\boldsymbol{\theta}}(\cdot)
  \colon \mathbf{x}_{\mathrm{rx}}
  \longmapsto P_{\mathrm{rx}}.
  \label{eq:radio-map-query}
\end{equation}
Querying the renderer across receiver locations yields a radio map under the specified BS configuration. The renderer parameters $\boldsymbol{\theta}$ consist of a hybrid environment $\mathcal{E}$ and editable radio source states $\mathcal{S}$, with
\begin{equation}
  \boldsymbol{\theta} = (\mathcal{E},\mathcal{S}),
  \qquad
  \mathcal{E} = (\mathcal{G},\mathcal{M}),
  \label{eq:mapping-state}
\end{equation}
where $\mathcal{G}$ encodes geometry and $\mathcal{M}$ encodes volumetric and surface responses. The geometry $\mathcal{G}$ also provides the urban map of buildings and tree canopies. \ours jointly reconstructs these components from smartphone GNSS and cellular measurements with 2D building and tree priors. Editing $\mathcal{S}$ changes the BS configuration for radio-map prediction while retaining the reconstructed environment.

Fig.~\ref{fig:framework} presents the overall system design. Design I (Sec.~\ref{sec:hybrid-environment}) constructs the hybrid environment representation for urban geometry and radio propagation (C1). Design II (Sec.~\ref{subsec:cross-tile-rendering}) instantiates $\mathcal{R}_{\boldsymbol{\theta}}$ through fully differentiable rendering across spatial tiles (C2). Design III (Sec.~\ref{subsec:joint-recovery}) jointly reconstructs the environment from GNSS and cellular measurements, extending urban reconstruction coverage and supporting radio prediction under new BS configurations (C3).

\subsection{\textbf{Design I:} Hybrid Environment Representation}
\label{sec:hybrid-environment}

Urban surfaces provide the boundaries and normals needed for structural mapping and surface interactions. A volumetric field describes spatially distributed attenuation, and material responses specify how paths interact with the recovered surfaces.

\begin{statementbox}{Surface, Density, and Material Fields}
The hybrid environment comprises a surface field and two propagation fields
\begin{equation}
  \mathcal{G} = H_{\mathcal{G}}, \qquad
  \mathcal{M} = \left(\Sigma_{\mathcal{M}},F_{\mathcal{M}}\right).
  \label{eq:composite-representation}
\end{equation}
The height field $H_{\mathcal{G}}$ describes urban surfaces. The density field $\Sigma_{\mathcal{M}}$ is defined across the scene, including building, canopy, and open regions. The bidirectional scattering distribution function (BSDF) $F_{\mathcal{M}}$ describes directional interactions at surfaces. The material fields are conditioned on carrier frequency (Sec.~\ref{subsec:joint-recovery}). Source parameters in $\mathcal{S}$ specify the radio query independently of these fields.
\end{statementbox}

\noindent The neural environment must jointly describe sharp solid boundaries and penetrable media, as illustrated in Fig.~\ref{fig:hybrid-field-motivation}. A density field captures cumulative penetration but learns sharp transitions inefficiently, while a surface field localizes boundaries but cannot represent distributed attenuation. We therefore retain both a surface manifold and volumetric density and align their occupied extents during reconstruction. This composite representation preserves surface and penetration fidelity while remaining fully differentiable.

\pg{Surface Manifold Modeling.}
Neural height fields have been used for terrain mapping in NEMos~\cite{dai2024neural}, photometric stereo~\cite{logothetis2024neural}, and GNSS-based urban mapping in SurfNeHF~\cite{jia2026surfnehf}. Our solid-surface component follows this representation and adopts the surface-aware rendering formulation of SurfNeHF. In \ours, this component is combined with volumetric density and explicit BS states in the broader hybrid representation. Predominantly opaque structures require a compact interaction surface with accessible normals. Representing the same structures only through volumetric samples spreads a sharp boundary over a three-dimensional region and makes the surface used for reflection indirect. We therefore parameterize urban surfaces with a neural height field implemented as a multilayer perceptron (MLP). The field maps each horizontal coordinate to a non-negative surface height,
\begin{equation}
  H_{\mathcal{G}}(x, y)
  = \operatorname{MLP}_{H}(x,y)
  = h \,\geqslant\, 0,
  \label{eq:nehf}
\end{equation}
with surface normals as
$
  \vec{\mathbf{n}} =
  \left[
  -{\partial H_{\mathcal{G}}}/{\partial x},\;
  -{\partial H_{\mathcal{G}}}/{\partial y},\;
  1
  \right]^\mathsf{T}.
  \label{eq:nehf-normal}
$
The height field supplies a compact surface state and analytically differentiable normals. It captures structures whose dominant RF interactions occur at a boundary, while avoiding the storage and parameterization cost of a dense urban mesh. It does not, however, describe signal transport through a spatially extended medium.

\pg{Scene-Wide Volumetric Density.}
A surface describes where an interaction occurs. A volumetric field provides an attenuation response along the segments that traverse the scene. Each tile represents the local portion of this field. At a given carrier frequency, we evaluate the density at position $(x,y,z)$ as
\begin{equation}
  \Sigma_{\mathcal{M}}(x, y, z)
  = \operatorname{MLP}_{\Sigma}(x,y,z)
  = \sigma,
  \label{eq:density}
\end{equation}
and compute the local propagation attenuation as $\delta(\mathbf{p}) = 1/\sigma(\mathbf{p})$.
The renderer queries density at sampled positions along a path. This field represents distributed attenuation throughout the mapped environment, with foliage providing a prominent example because attenuation can accumulate over a path through the canopy. Building surfaces remain explicit in $H_{\mathcal{G}}$ alongside the volumetric representation.

\begin{figure*}[!t]
  \centering
  \edef\bandfigureheight{\the\dimexpr0.205\textwidth\relax}
  \begin{minipage}[t]{0.58\textwidth}
    \vspace*{0pt}
    \centering
    \includegraphics[height=\bandfigureheight]{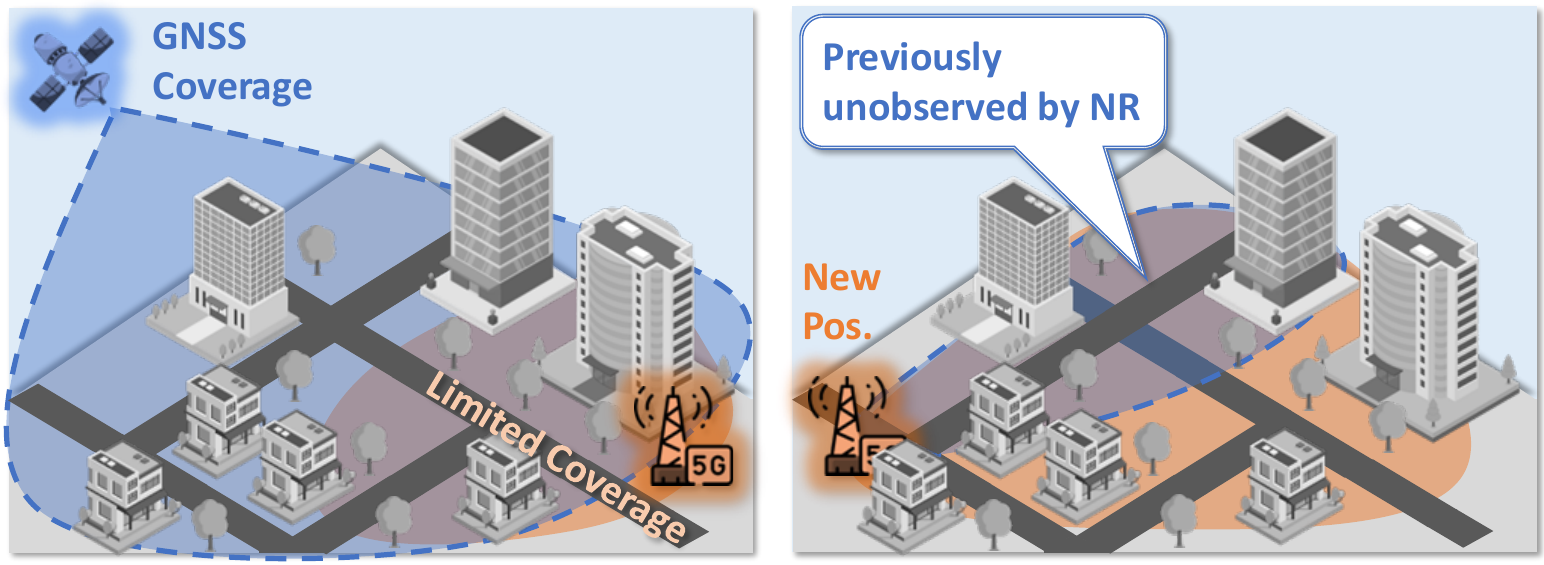}
    \captionof{figure}{\textbf{Complementary GNSS Observations.} Satellite paths complement the spatial and angular coverage of fixed cellular observations. They constrain urban geometry that also supports cellular prediction.}
    \label{fig:freq-transfer}
  \end{minipage}
  \hfill
  \begin{minipage}[t]{0.40\textwidth}
    \vspace*{0pt}
    \centering
    \includegraphics[height=\bandfigureheight]{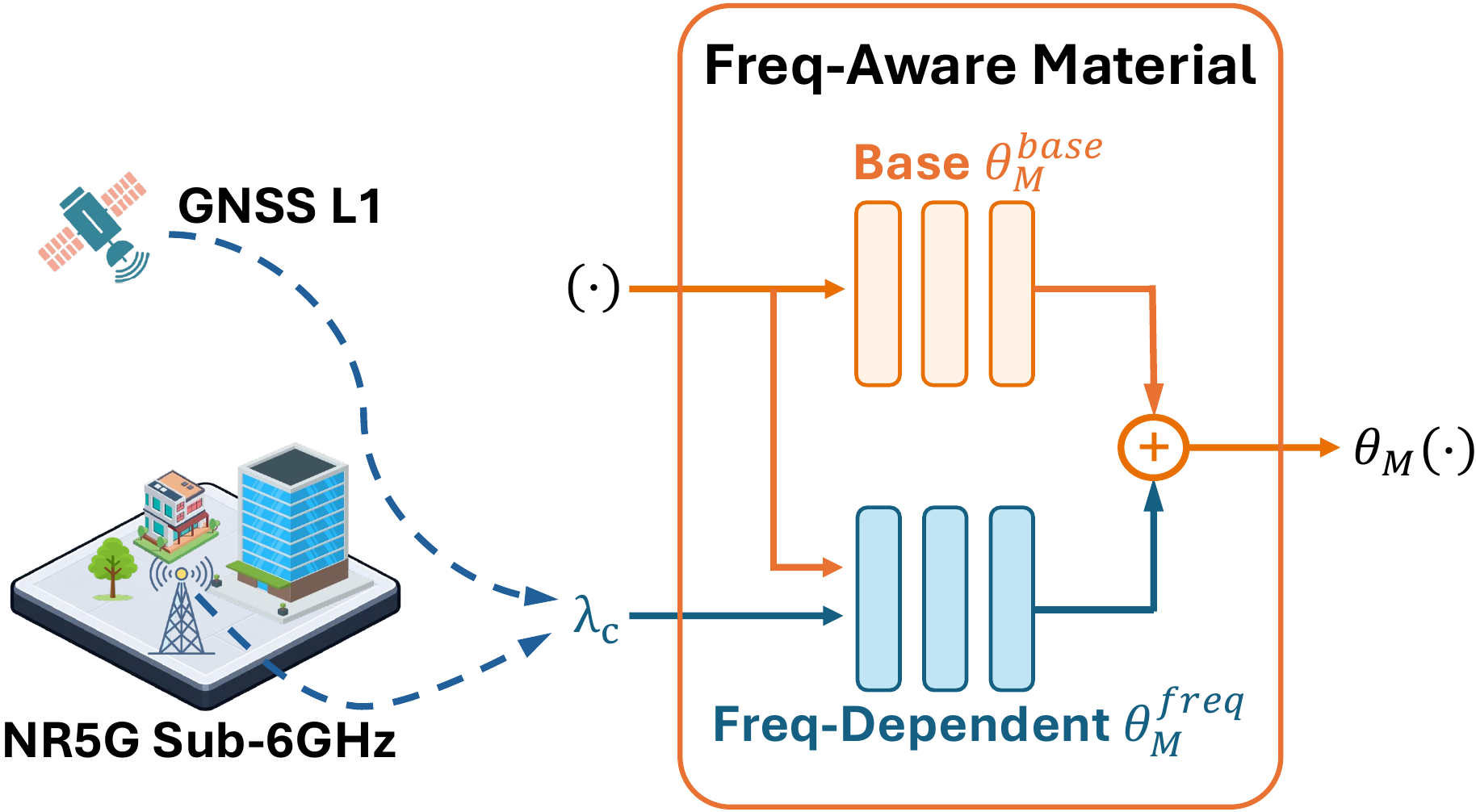}
    \captionof{figure}{\textbf{Frequency-Aware Materials.} A shared base and a frequency-dependent term model directional surface responses and volumetric attenuation at each observed carrier frequency.}
    \label{fig:frequency-aware-materials}
  \end{minipage}
\end{figure*}

\pg{Surface Material Modeling.}
Geometry determines where a path interacts but not how strongly the surface responds. A location-independent coefficient cannot express material changes across an urban scene, while a direction-independent value cannot distinguish different incident and outgoing paths. Following SurfNeHF~\cite{jia2026surfnehf}, we model surface interactions independently of geometry using a spatially varying BSDF with the Rusinkiewicz half-angle representation~\cite{rusinkiewicz1998new}. For incident and outgoing directions $\hat{\mathbf{\omega}}_i$ and $\hat{\mathbf{\omega}}_o$, $\theta_h$ measures the elevation of their half vector relative to the surface normal and $\theta_d$ measures the directional deviation from that half vector. The surface interaction attenuation is
\begin{equation}
  F_{\mathcal{M}}\left(\mathbf{p_x}, \hat{\mathbf{n}}, \hat{\mathbf{\omega}}_{i}, \hat{\mathbf{\omega}}_{o}\right)
  = \operatorname{MLP}_{F}\left(\mathcal{\gamma}(\mathbf{p_x}), \cos{\theta_h}, \cos{\theta_d} \right)
  \cdot \langle \hat{\mathbf{n}}, \hat{\mathbf{\omega}}_{i} \rangle,
  \label{eq:bsdf}
\end{equation}
where $\mathcal{\gamma}(\mathbf{p_x})$ is the positional encoding of the surface point.
The spatial input captures scene-wide material variation, while the angular inputs capture direction-dependent surface attenuation across propagation paths.

\pg{Explicit BS Parameterization for Relighting.}
Relighting is enabled by making each BS an explicit part of $\mathcal{S}$ rather than a latent condition embedded in the environment. For $N_{\mathrm{BS}}$ base stations, we define
\begin{equation}
  \mathcal{S}
  = \left\{
  \left(
  \mathbf{p}^{(t)}, a^{(t)}, e^{(t)}, b_{\mathrm{h}}^{(t)}, b_{\mathrm{v}}^{(t)},
  P_{\mathrm{tx}}^{(t)}
  \right)
  \right\}_{t=1}^{N_{\mathrm{BS}}},
  \label{eq:bs-parameterization}
\end{equation}
where $\mathbf{p}^{(t)}$ is its 3D position, $a^{(t)}$ and $e^{(t)}$ are antenna azimuth and elevation, $b_{\mathrm{h}}^{(t)}$ and $b_{\mathrm{v}}^{(t)}$ are horizontal and vertical beamwidths, and $P_{\mathrm{tx}}^{(t)}$ is transmit power. For a departure direction $\hat{\boldsymbol{\omega}}$, the directional source power is obtained as
\begin{equation}
  P_{\mathrm{src}}^{(t)}(\hat{\boldsymbol{\omega}})
  = P_{\mathrm{tx}}^{(t)}
    G_{\mathrm{3GPP}}(\hat{\boldsymbol{\omega}};a^{(t)},e^{(t)},
    b_{\mathrm{h}}^{(t)},b_{\mathrm{v}}^{(t)}),
  \label{eq:directional-source-power}
\end{equation}
using the 3GPP antenna model~\cite{3gpp38901}. This parametric sector-pattern approximation models the effective source response. The parameters determine the path origin, incident directions, and directional gain, while $H_{\mathcal{G}}$, $\Sigma_{\mathcal{M}}$, and $F_{\mathcal{M}}$ remain reusable environment states. Editing any BS tuple in $\mathcal{S}$ changes $\boldsymbol{\theta}$ and therefore changes $\mathcal{R}_{\boldsymbol{\theta}}(\cdot)$ without fitting a new environment. Because every tuple component enters the parameterized renderer differentiably, the same formulation permits fitting effective BS parameters and evaluating proposed configurations. Source fitting estimates an effective state under this antenna model.

\subsection{\textbf{Design II:} Dynamic Tiling}
\label{subsec:cross-tile-rendering}

To address \textbf{(C2)}, we divide the environment into independently parameterized tiles. Each query loads the tiles that its candidate paths traverse. The renderer composes the interactions in path order, preserving propagation across tile boundaries as the mapped area grows.

\pg{Spatial Tiles for Local Fidelity.}
A fixed-capacity neural model struggles to retain fine-grained fidelity as the represented area grows~\cite{wang2026city}. Therefore, we divide the environment into spatial tiles with independently maintained parameters. To retain local detail, tile $i$ maintains independent parameters $\boldsymbol{\theta}^{(i)}$, including $\mathcal{G}^{(i)}$, $\mathcal{M}^{(i)}$, and $\mathcal{S}^{(i)}$. Each component is indexed by its tile and applies only within that spatial support. In particular, each height field returns zero outside its tile, giving the complete surface as $H_{\mathrm{all}}(x,y) = \max_i H_{\mathcal{G}}^{(i)}(x,y)$. This coordinate-based ownership expands representation capacity without neural gating. Yet the spatial decomposition alone is insufficient because cellular paths can cross several tiles and depend on their ordered physical interactions.

\pg{Tile Loading and Path Composition.}
The renderer combines the tiles traversed by each candidate path into one propagation environment. The tile loader $\mathcal{D}$ receives the receiver positions $\mathbf{x}_{\mathrm{rx}}$ and the full set of tile parameters $\{\boldsymbol{\theta}^{(i)}\}_{\mathrm{all}}$. It queries a cache of reconstructed heights to identify $\mathcal{I}_{\mathrm{rx}}$, the union of tile indices intersected by all candidate paths sampled from the receiver batch
\begin{equation}
  \mathcal{D}\colon
  \left(\mathbf{x}_{\mathrm{rx}},
    \{\boldsymbol{\theta}^{(i)}\}_{\mathrm{all}}\right)
  \longmapsto
  \boldsymbol{\theta}
  = \{\boldsymbol{\theta}^{(i)}\}_{i\in \mathcal{I}_{\mathrm{rx}}}.
  \label{eq:tile-dispatcher}
\end{equation}
The selected representations jointly instantiate $\mathcal{R}_{\boldsymbol{\theta}}$ for each complete path instead of producing independent predictions within each tile. Rendering retains the physical path order across tile boundaries, and gradients reach every contributing parameter. This preserves complete paths across tiles while allowing different queries to draw from different parts of the environment. Fig.~\ref{fig:cross-tile-rendering} illustrates this process.

\pg{Differentiable Surface Intersection.}
A binary surface intersection provides a path coordinate but changes the active sample abruptly when the learned height crosses a ray. This behavior obstructs inverse optimization of the geometry. We instead use a differentiable surface-intersection procedure~\cite{jia2026surfnehf} to connect the height field to propagation. For each transmitter and user equipment (UE) pair, the renderer resamples candidate ray directions from the UE over the surrounding environment. Along each ray, sampled depth $z_s$ receives occupancy $\alpha_s=\exp[-\lambda\max(0,z_s-z_h)]$, where $z_h$ is the height at its projected horizontal coordinate. These occupancies yield volumetric weights $w_s=T_s\alpha_s$, with $T_s=\prod_{j<s}(1-\alpha_j)$. Using soft volumetric rendering, the surface intersection is computed as
\begin{equation}
  \mathbf{p_x}
  = \sum_s w_s \mathbf{p}_s
  = \sum_s T_s\alpha_s\mathbf{p}_s.
  \label{eq:surface-intersection}
\end{equation}
Each recovered $\mathbf{p_x}$ is then connected to the transmitter to form a candidate surface interaction path. The direct path from the transmitter to the UE provides the line-of-sight (LOS) path. This weighted coordinate changes continuously with the predicted height and exposes gradients to $H_{\mathcal{G}}$. We further compute $\mathbb{I}_{\text{hit}} = \sum_s w_s \operatorname{softmax}(\kappa w_s)$ to concentrate the response on the primary intersection, where $\kappa$ controls the concentration. Fig.~\ref{fig:surface-aware-rendering} shows how the recovered intersections enter composite path rendering. This provides the surface-interaction component for radio signal synthesis.

\pg{Radio Signal Synthesis.}
The preceding modules recover candidate rays and surface intersections, determine their visibility, and provide the parameters from every traversed tile. Radio signal synthesis then integrates the propagation physics along these paths to compute the received power at each queried receiver. Along each path, the renderer applies free-space loss to its segments, accumulates volumetric penetration through sampled media, and evaluates the BSDF at the surface interaction. The synthesis accounts for both LOS and non-line-of-sight (NLOS) propagation paths.
Let $\mathcal{P}_k$ denote a path from source $t$ to receiver $r$, with $k=0$ representing the LOS path and $k \in \mathcal{K}$ representing a surface-interaction path. We consider one reflection or scattering event per NLOS path. The renderer enumerates direct and single-interaction paths. Formally,
\begin{multline}
  P_{\mathrm{rx}}^{(r,t)} = \Bigg(
    \sum_{k \in \{0\} \cup \mathcal{K}}
    \sqrt{P_{\mathrm{src}}^{(t)}(\hat{\boldsymbol{\omega}}^{(k,t)})}
    \cdot \mathbb{I}_{\mathrm{vis}}^{(k,t)} \cdot \mathbb{I}_{\text{hit}}^{(r,k)}
    \cdot L_{\mathrm{FS}}^{(r,k)} \cdot L_{\mathrm{FS}}^{(k,t)} \\
    \cdot \underbrace{\vphantom{\displaystyle \prod_{m \in \mathcal{P}_k} F_{\mathcal{M}}(\mathbf{p}_x^{(k)},\hat{\boldsymbol{\omega}}_{i}^{(k)})}\Big( \prod_{m \in \mathcal{P}_k} \delta_m \Delta d \Big)}_{\text{Volumetric Penetration}}
    \cdot \underbrace{\vphantom{\displaystyle \prod_{m \in \mathcal{P}_k} F_{\mathcal{M}}(\mathbf{p}_x^{(k)},\hat{\boldsymbol{\omega}}_{i}^{(k)})}F_{\mathcal{M}}\big(\mathbf{p}_x^{(k)}, \mathbf{\hat{n}}^{(k)}, \hat{\boldsymbol{\omega}}_{i}^{(k)}, \hat{\boldsymbol{\omega}}_{o}^{(k)}\big)}_{\text{Surface Interaction}}
  \Bigg)^2,
  \label{eq:render_final}
\end{multline}
where $L_{\mathrm{FS}}^{(a,b)}=c/(4\pi f d_{a,b})$ is the free-space amplitude factor between $a$ and $b$. The visibility and hit terms gate each candidate contribution, while the penetration and BSDF terms describe medium and surface interactions. The two factors cover the receiver-to-interaction and interaction-to-source segments, and reduce to $L_{\mathrm{FS}}^{(r,t)}$ for the direct path with $k=0$. The term $\delta_m$ gives local attenuation over a step of length $\Delta d$, while the product over $\mathcal{P}_k$ accumulates penetration through sampled media. The BSDF term evaluates the reconstructed interaction point from its position, normal, and incident and outgoing directions. Editing $\mathcal{S}$ updates path origins, directions, and antenna gains without relearning $\mathcal{G}$ and $\mathcal{M}$.

\begin{figure}[!t]
  \centering
  \subfloat[Satellite Imagery]{\includegraphics[width=0.32\linewidth]{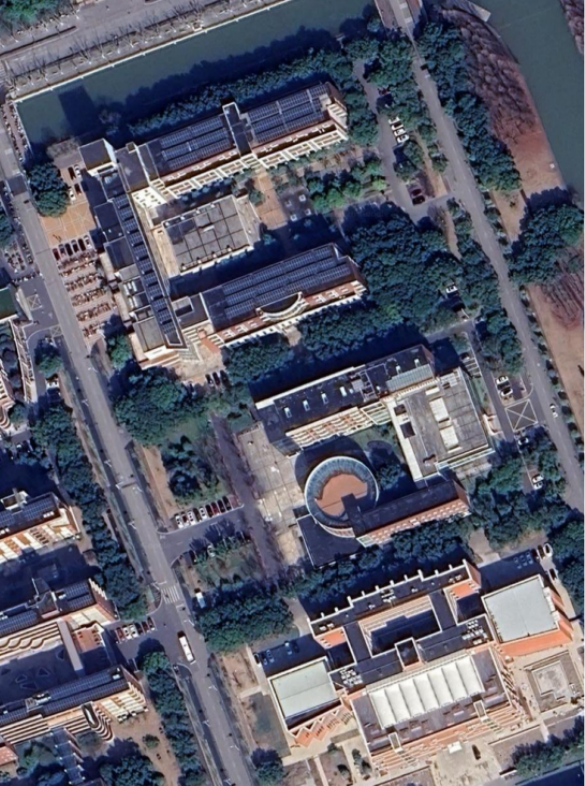}}\hfill
  \subfloat[Building Footprints]{\includegraphics[width=0.32\linewidth]{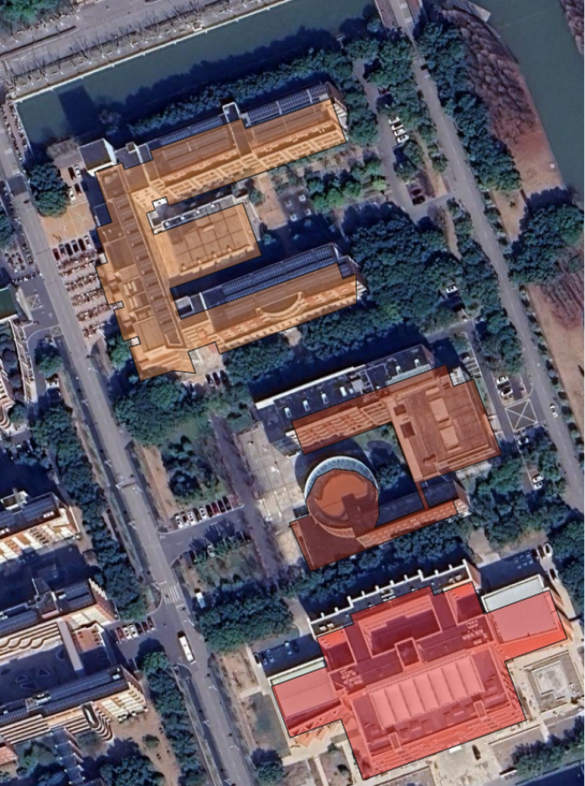}}\hfill
  \subfloat[Canopy Masks]{\includegraphics[width=0.32\linewidth]{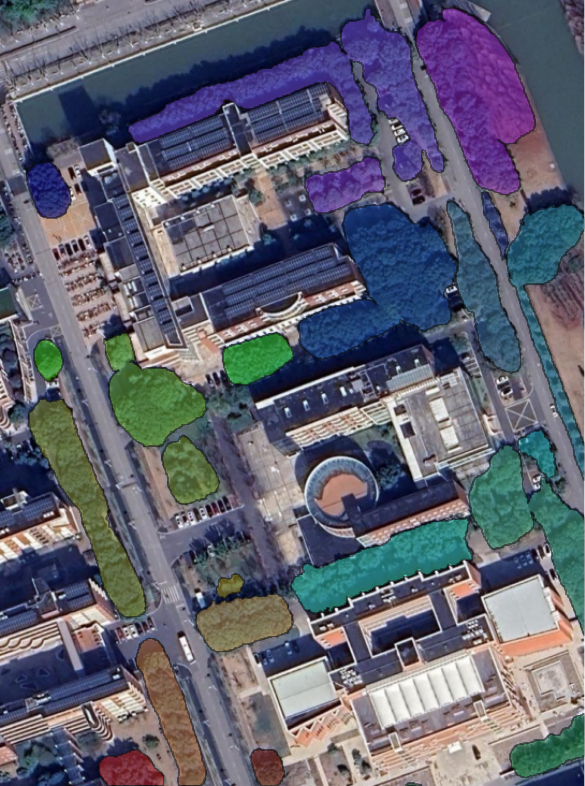}}
  \caption{\textbf{Building and Canopy Priors.} The satellite image (a) supplies building footprints (b) and tree canopy masks (c) for reconstruction.}
  \label{fig:sat-seg}
  \Description{Satellite imagery provides building and tree masks for the occupancy prior.}{}
\end{figure}

\pg{Soft Visibility Check.}
UE-side resampling establishes the segment from the UE to each recovered intersection, but the segment from intersection $k$ to transmitter $t$ may still be blocked. We cast a shadow ray along this segment and assign each sample a clearance score $v_q=\operatorname{sigmoid}(z_q-H_{\mathcal{G}}(x_q,y_q))$. The soft visibility is then computed as
\begin{equation}
  \mathbb{I}_{\mathrm{vis}}^{(k,t)}
  = \sum_{q=1}^{N_{\mathrm{vis}}}
    \operatorname{softmax}\!\left(-\frac{v_q}{\tau}\right) v_q,
  \label{eq:soft-visibility}
\end{equation}
where $\tau$ controls concentration toward the smallest sample score~\cite{jia2026surfnehf}. The indicator approaches one when the segment is unobstructed and zero when an intervening surface blocks the path, while remaining differentiable with respect to the learned geometry.

\subsection{\textbf{Design III:} Joint GNSS and Cellular Reconstruction}
\label{subsec:joint-recovery}

To address \textbf{(C3)}, we recover the hybrid environment from cellular and GNSS signal strengths through inverse rendering. GNSS contributes spatial and angular observations beyond fixed cellular BSs, while frequency-aware materials connect both modalities through shared geometry. GNSS provides additional constraints for recovering buildings and canopies over the surveyed area. This geometry forms the urban map and enters the radio-map predictor together with the learned propagation responses.

\pg{Complementary GNSS Observations.}
GNSS satellites provide wider spatial support and more diverse incident directions than fixed cellular BSs. Fig.~\ref{fig:freq-transfer} illustrates how satellite paths complement observations from the fixed cellular deployment. We associate each observation with the tile whose occupancy mask intersects its propagation path. Observations with high residuals are reassigned as the reconstructed geometry evolves. These observations constrain geometry and material responses across the represented area. GNSS and cellular observations thus enter the same reconstruction problem through their respective paths and carrier frequencies.

\pg{Explicit Satellite Source Model.}
We extend the source formulation in $\mathcal{S}$ with a planar source for each GNSS satellite~\cite{jia2026surfnehf}. Since receiver displacement is negligible relative to orbital altitude, satellite $t$ uses one incident direction $\hat{\omega}^{(t)}_i$ across receivers and an angle-invariant learnable source power, $P_{\mathrm{src}}^{(t)}(\hat{\boldsymbol{\omega}})=P_{\mathrm{sat}}^{(t)}$ for every $\hat{\boldsymbol{\omega}}$. For an observation with carrier wavelength $\lambda_c$, Eq.~\eqref{eq:render_final} uses this source state with material parameters $\boldsymbol{\theta}_{\mathcal{M}}(\lambda_c)$. All other path, visibility, penetration, and surface-interaction terms remain unchanged, allowing the same renderer to process GNSS and NR observations.

\pg{Frequency-Aware Material Representation.}
GNSS and NR observe the same physical geometry, so they share $H_{\mathcal{G}}$. Their carrier wavelengths nevertheless produce different penetration and surface responses. Fig.~\ref{fig:frequency-aware-materials} summarizes this shared-geometry and frequency-aware formulation. We condition the material representation on carrier wavelength as
\begin{equation}
  \boldsymbol{\theta}_{\mathcal{M}}(\lambda_c)
  = \boldsymbol{\theta}_{\mathcal{M}}^{\mathrm{base}}
  + \boldsymbol{\theta}_{\mathcal{M}}^{\mathrm{freq}}(\lambda_c).
  \label{eq:frequency-conditioned-material}
\end{equation}
Here, $\boldsymbol{\theta}_{\mathcal{M}}=(\Sigma_{\mathcal{M}},F_{\mathcal{M}})$ denotes the density and BSDF components. The base term captures their shared structure, while the frequency term captures band-specific penetration and surface interactions. The corresponding carrier frequency $f=c/\lambda_c$ determines the two free-space factors in Eq.~\eqref{eq:render_final}. Each observation selects its material parameters and explicit source state. Joint GNSS and NR reconstruction learns both material components, while NR also recovers the explicit BS states in $\mathcal{S}$. The shared term transfers environmental structure across modalities, and the frequency term permits different attenuation at each observed band. This formulation models the measured bands without requiring identical GNSS and cellular propagation responses.

\begin{figure*}[!t]
  \centering
  \newsavebox{\datasettable}
  \newsavebox{\datasetcaption}
  \newsavebox{\testbedcaption}
  \newsavebox{\testbedmaps}
  \sbox{\datasettable}{%
    \begin{minipage}{0.39\textwidth}
      \centering
    \begingroup
    \scriptsize
    \setlength{\tabcolsep}{1.5pt}
    \setlength{\arrayrulewidth}{0.8pt}
    \renewcommand{\arraystretch}{1.07}
    \arrayrulecolor{black}
    \begin{tabularx}{\linewidth}{|>{\raggedright\arraybackslash}m{0.8cm}|>{\centering\arraybackslash}m{1.0cm}|>{\centering\arraybackslash}m{1.0cm}|>{\centering\arraybackslash}m{1.15cm}|>{\centering\arraybackslash}X|}
      \hline
      \rowcolor{black!92}
      \textcolor{white}{\textbf{Scene}}             &
      \textcolor{white}{\textbf{Samples} (GNSS)}  &
      \textcolor{white}{\textbf{Samples} (5G NR)} &
      \textcolor{white}{\textbf{Area~(m$^2$)}}      &
      \textcolor{white}{\textbf{Environment}}       \\ \hline
      A & 656k & 239k & 532,600 & {Open urban}          \\ \hline
      \rowcolor{black!4}
      B & 291k & 40k  & 213,704 & {Dense urban}         \\ \hline
      C & 258k & 40k  & 179,863 & {Vegetation-rich}     \\ \hline
      \rowcolor{black!4}
      D & 171k & 35k  & 94,976  & {Irregular buildings} \\ \hline
      E & 112k & 20k  & 129,301 & {Courtyard buildings} \\ \hline
      \rowcolor{heliosorange!22}
      \textbf{Total} & \textbf{1,488k} & \textbf{374k} & \textbf{1,150,444} & / \\ \hline
    \end{tabularx}
    \endgroup
    \end{minipage}%
  }
  \sbox{\datasetcaption}{%
    \begin{minipage}{0.39\textwidth}
      \centering
      \vspace*{-6pt}
      \captionof{table}{\textbf{Dataset Profiles by Scene.}}
      \label{tab:dataset-statistics}
    \end{minipage}%
  }
  \sbox{\testbedcaption}{%
    \begin{minipage}{0.59\textwidth}
      \captionof{figure}{\textbf{Campus Testbed.} Scene boundaries (left) and GNSS sample distribution (right).}
      \label{fig:testbed}
    \end{minipage}%
  }
  \sbox{\testbedmaps}{%
    \begin{minipage}{0.59\textwidth}
      \noindent
      \includegraphics[width=0.49\linewidth]{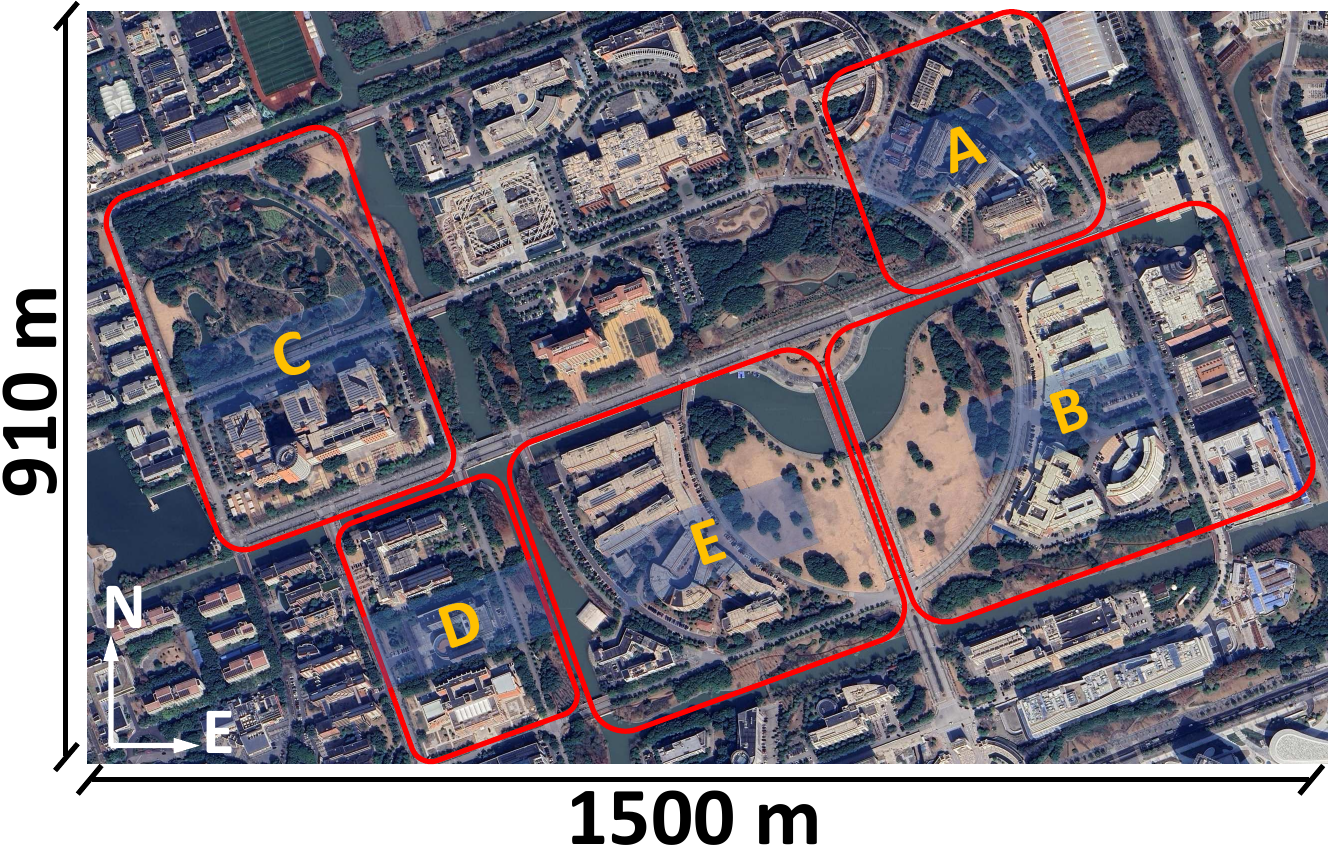}%
      \hfill
      \includegraphics[width=0.49\linewidth]{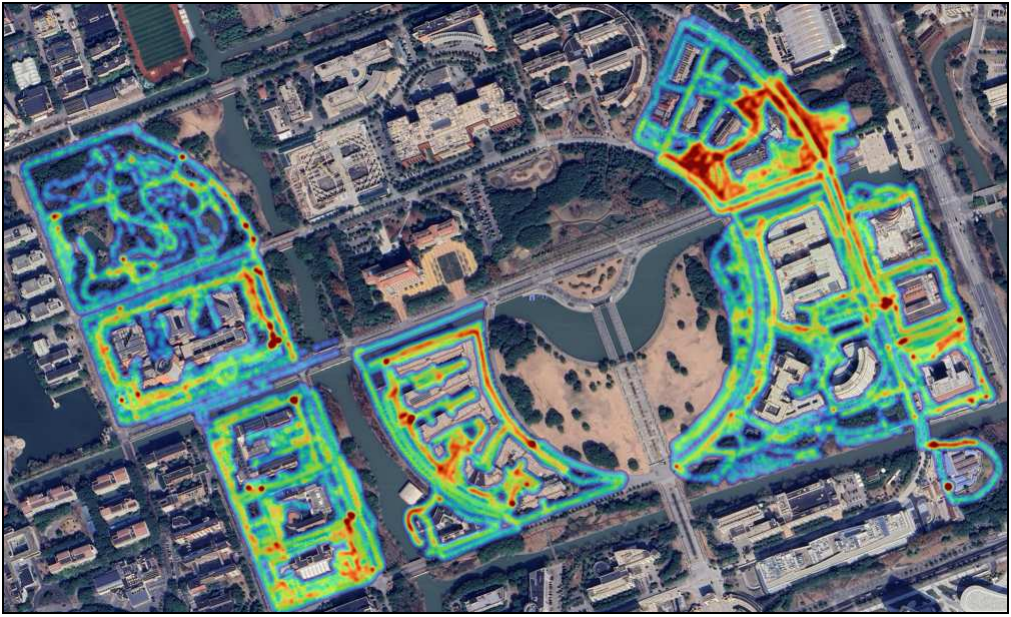}
    \end{minipage}%
  }
  \edef\testbedheight{\the\dimexpr\ht\datasettable+\dp\datasettable+
    \ht\datasetcaption+\dp\datasetcaption-\ht\testbedcaption-\dp\testbedcaption\relax}
  \begin{minipage}[t]{0.59\textwidth}
    \vspace*{0pt}
    \centering
    \resizebox*{!}{\testbedheight}{\usebox{\testbedmaps}}\par\nointerlineskip
    \noindent\usebox{\testbedcaption}\par
  \end{minipage}
  \hfill
  \begin{minipage}[t]{0.39\textwidth}
    \vspace*{0pt}
    \noindent\usebox{\datasetcaption}\par\nointerlineskip
    \noindent\usebox{\datasettable}\par
  \end{minipage}
\end{figure*}

\pg{2D Occupancy Prior.}
Wireless measurements constrain integrated path effects rather than directly observing occupied space. Signal error alone can therefore create unsupported geometry or density to explain a small set of paths. We use a weak 2D occupancy prior to restrict where physical structures may exist~\cite{jia2026surfnehf}. Fig.~\ref{fig:sat-seg}(a) shows the source satellite image. Building footprints come from Google Maps~\cite{google_maps}, as shown in Fig.~\ref{fig:sat-seg}(b), while Grounded SAM extracts the tree masks shown in Fig.~\ref{fig:sat-seg}(c)~\cite{kirillov2023segany,ren2024grounded,liu2023grounding}. The masks provide occupancy information without prescribing three-dimensional heights or densities. The objective below includes mask regularization, so reconstruction uses environmental priors as well as radio measurements.

\pg{Scheduled Joint Optimization.}
Optimizing GNSS and NR uniformly from a random initialization is unstable. Cellular residuals may move an incorrect surface or alter a source state before the environment has been reconstructed. We therefore begin with a GNSS warm-up and then alternate GNSS and NR updates. GNSS supplies geometric constraints across the surveyed area, while NR refines band-specific responses and explicit BS states. For observation source $a \in \{\mathrm{gnss},\mathrm{nr}\}$, the signal loss is $\mathcal{L}_{a}=\mathbb{E}(\|P_{\mathrm{rx}}^{a}-\hat{P}_{\mathrm{rx}}^{a}\|^2)$. The joint objective is
\begin{equation}
  \begin{aligned}
    \mathcal{L}_{\text{total}}
    &= \lambda_{\text{Prx}}\left(
       \mathcal{L}_{\mathrm{gnss}} +
       \mathcal{L}_{\mathrm{nr}}\right) \\
    &\quad + \lambda_{\text{align}} \mathcal{L}_{\text{align}}
       + \lambda_{\text{mask}} \mathcal{L}_{\text{mask}}.
  \end{aligned}
  \label{eq:total}
\end{equation}
GNSS and NR contribute equally to the signal term. We extract $H_{\mathrm{density}}$ from the vertical density cumulative distribution function (CDF) using soft $\alpha$-quantile weighting~\cite{cuturi_differentiable_2019}. The alignment loss $\mathcal{L}_{\text{align}} = \mathbb{E}(\| H_{\mathcal{G}} - H_{\mathrm{density}} \|^2)$ matches the occupied extents of the two implicit fields. The mask term $\mathcal{L}_{\text{mask}} = \mathcal{L}_{\text{open}} + \mathcal{L}_{\text{occ}}$ suppresses unsupported structures and constrains occupied regions. During NR rounds, source-state updates alternate with frequency-aware material updates so that neither component absorbs the complete cellular residual.

\pg{Dual-Map Exportation.}
For urban mapping, evaluating $H_{\mathcal{G}}(x,y)$ on a horizontal grid gives the building and canopy envelope used in the urban-map evaluation. These spatial queries support direct inspection of site structure, such as comparing building or canopy heights across the site. For radio mapping, evaluating the renderer at a grid of receiver positions gives the received-power map for the selected band and source. The renderer samples $\Sigma_{\mathcal{M}}$ along each path to account for distributed attenuation at that band. Queries for multiple sources provide the power values used in coverage and interference analyses. The map outputs are evaluated in Secs.~\ref{subsec:eval-geom} and \ref{subsec:eval-rsrp}. Sec.~\ref{sec:downstream-use-cases} illustrates downstream applications through two cellular planning case studies.
\section{IMPLEMENTATION}
\label{sec:impl}

\pg{Smartphone Data Acquisition.}
We collect campus-scale signal-strength measurements for 6~months using Samsung Galaxy S21, Xiaomi Mi 10, and Google Pixel 7 smartphones. Google GNSS Logger~\cite{google_gnsslogger} records per-satellite GNSS measurements at 1~Hz, while CellularZ~\cite{cellularz} logs 5G NR RSRP and serving-cell metadata every 0.5~seconds. We remove samples inside 2D building footprints from Google Maps~\cite{google_maps}, and retain GNSS observations from the L1 band (1.575~GHz).

\pg{Neural Architecture.}
Each tile's $H_{\mathcal{G}}$ uses an 8-layer MLP with a hidden dimension of 256 and a skip connection at layer 4, while $\Sigma_{\mathcal{M}}$ uses a 4-layer MLP with a hidden dimension of 64. The BSDF $F_{\mathcal{M}}$ uses a 4-layer MLP with a hidden dimension of 128. Networks use positional encoding~\cite{vaswani2017attention} with 6 frequency levels and base 2.0. The frequency-aware components $\Sigma_{\mathcal{M}}^{\mathrm{freq}}(\lambda_c)$ and $F_{\mathcal{M}}^{\mathrm{freq}}(\lambda_c)$ each use a 3-layer MLP with a hidden dimension of 64, while $\mathcal{S}$ remains explicit. Soft $\alpha$-quantile weighting uses $\tau=0.05$ and $\alpha=0.95$.

\pg{Rendering Configuration.}
Receiver-centric ray sampling covers $360^\circ$ horizontally and $90^\circ$ vertically at $10^\circ$ angular resolution, with $128$ points sampled uniformly per ray. The sampling distance follows the scene radius, typically $200$--$500$\,m. A grid-based height cache stores the maximum reconstructed height per $20\,\text{m} \times 20\,\text{m}$ cell ($\sim$0.23\,MB for our $1.5\,\text{km} \times 0.9\,\text{km}$ campus) and lets the tile loader select the tiles traversed by each batch of candidate paths.

\pg{Offline Reconstruction.}
We use the Adam optimizer with an initial learning rate of $1 \times 10^{-3}$ and cosine annealing to $\eta_{min} = 1 \times 10^{-6}$. GNSS updates use a batch size of 96, while 5G NR updates use a batch size of 64 and MSE loss on RSRP. The loss weights are $\lambda_{\text{Prx}}=0.75$, $\lambda_{\text{align}}=0.20$, and $\lambda_{\text{mask}}=0.05$. Optimization begins with a $7k \sim 9k$ GNSS warm-up and then alternates equally weighted GNSS and NR mini-batches under Eq.~\eqref{eq:total}. This initial period takes $\sim$1 hour on an NVIDIA RTX 3090 with 24\,GB VRAM. We randomly initialize each target BS within a coarsely localized $500 \times 500$\,m area, then alternate explicit source and frequency-aware material updates. The joint phase takes another $12k \sim 16k$ iterations and converges in $\sim$1--2 hours on the same GPU.
\section{SYSTEM EVALUATION}
\label{sec:evaluation}

\begin{figure*}[!t]
  \centering
  \newsavebox{\geometrytable}
  \newsavebox{\geometrycaption}
  \newsavebox{\surfacecaption}
  \sbox{\geometrytable}{%
  \begin{minipage}{0.355\textwidth}
    \centering
    \vspace*{-6pt}
    \captionof{table}{\textbf{3D Reconstruction Performance.} Metrics are balanced accuracy (BA) and F1 score.}
    \label{tab:geom-metrics}%
    \begingroup
    \footnotesize
    \setlength{\tabcolsep}{2pt}
    \setlength{\arrayrulewidth}{0.8pt}
    \renewcommand{\arraystretch}{1.35}
    \arrayrulecolor{black}
    \begin{tabularx}{\linewidth}{|>{\raggedright\arraybackslash}m{1.1cm}|*{4}{>{\centering\arraybackslash}X|}}
      \hline
      \rowcolor{black!92}
                   & \multicolumn{2}{c|}{\textcolor{white}{\textbf{Overall}}}
                   & \textcolor{white}{\textbf{Building}}
                   & \textcolor{white}{\textbf{Tree}} \\ \cline{2-5}
      \rowcolor{black!92}
      \textcolor{white}{\textbf{Dataset}}
                   & \textcolor{white}{\textbf{$^\uparrow$BA\ (\%)}}
                   & \textcolor{white}{\textbf{$^\uparrow$F1 (\%)}}
                   & \textcolor{white}{\textbf{$^\uparrow$F1 (\%)}}
                   & \textcolor{white}{\textbf{$^\uparrow$F1 (\%)}} \\ \hline
      Scene A & 90.09 & 85.55 & 88.83 & 90.02 \\ \hline
      \rowcolor{black!4}
      Scene B & 90.39 & 80.52 & 89.39 & 93.49 \\ \hline
      Scene C & 87.09 & 72.71 & 86.65 & 85.71 \\ \hline
      \rowcolor{black!4}
      Scene D & 92.20 & 86.91 & 92.17 & 91.66 \\ \hline
      Scene E & 84.61 & 80.16 & 86.57 & 76.63 \\ \hline
      \rowcolor{heliosorange!22}
      \textbf{All} & \textbf{88.72} & \textbf{79.82} & \textbf{88.89} & \textbf{86.71} \\ \hline
    \end{tabularx}
    \endgroup
  \end{minipage}%
  }
  \sbox{\geometrycaption}{%
    \begin{minipage}{0.375\textwidth}
      \captionof{figure}{\textbf{3D Reconstruction Performance.} RFDT w/~GNSS uses GNSS and 5G.}
      \label{fig:eval-geom}
    \end{minipage}%
  }
  \sbox{\surfacecaption}{%
    \begin{minipage}{0.245\textwidth}
      \captionof{figure}{\textbf{Surface-Level Visualization.} Overhead and tilted views show reconstructed buildings and tree canopies.}
      \label{fig:eval-geom-library}
    \end{minipage}%
  }
  \edef\geometryheight{\the\dimexpr\ht\geometrytable+\dp\geometrytable\relax}
  \edef\geometryplotheight{\the\dimexpr\geometryheight-\ht\geometrycaption-\dp\geometrycaption\relax}
  \edef\surfaceplotheight{\the\dimexpr(\geometryheight-\ht\surfacecaption-\dp\surfacecaption-2pt)/2\relax}
  \begin{minipage}[t]{0.355\textwidth}
    \vspace*{0pt}
    \noindent\usebox{\geometrytable}\par
  \end{minipage}
  \hfill
  \begin{minipage}[t]{0.375\textwidth}
    \vspace*{0pt}
    \centering
    \includegraphics[height=\geometryplotheight]{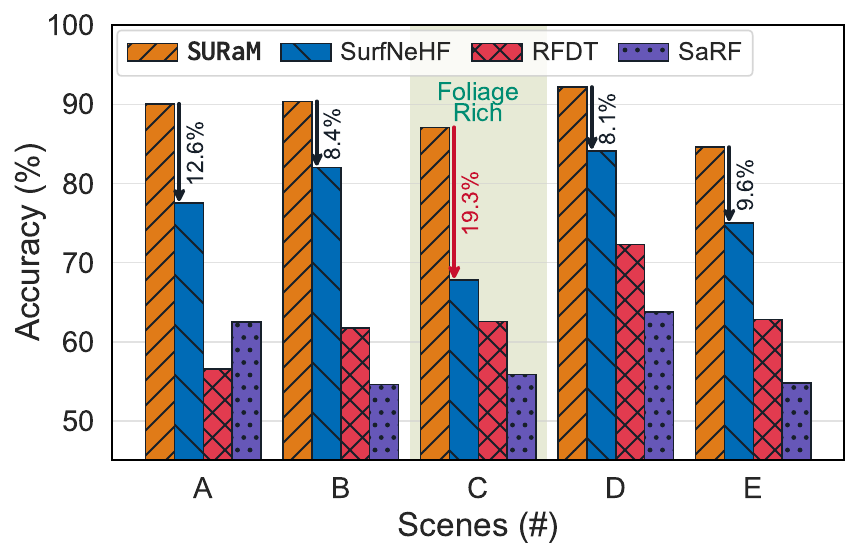}\par\nointerlineskip
    \noindent\usebox{\geometrycaption}\par
  \end{minipage}
  \hfill
  \begin{minipage}[t]{0.245\textwidth}
    \vspace*{0pt}
    \centering
    \includegraphics[height=\surfaceplotheight]{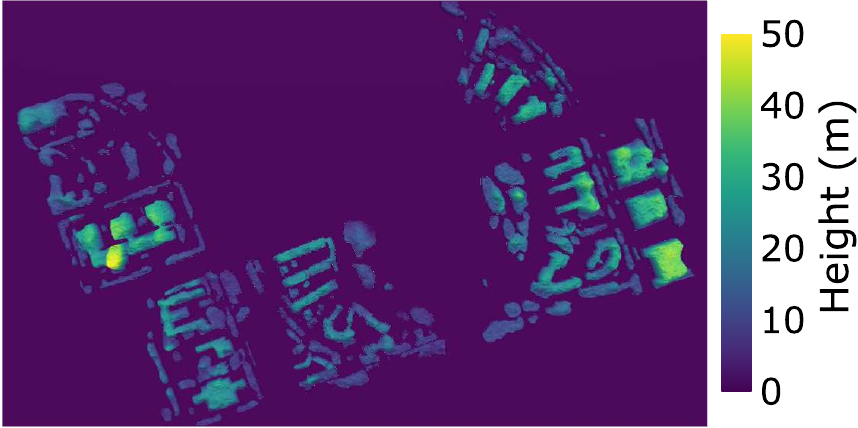}\par\nointerlineskip
    \vspace{2pt}
    \includegraphics[height=\surfaceplotheight]{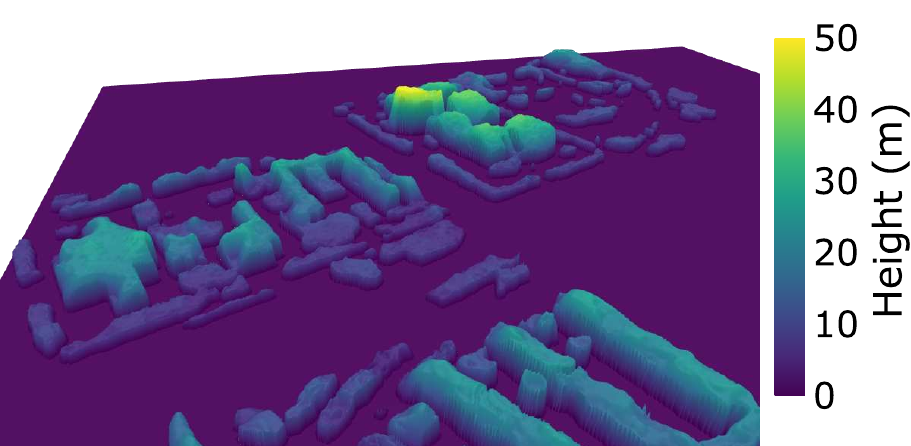}\par\nointerlineskip
    \noindent\usebox{\surfacecaption}\par
  \end{minipage}
\end{figure*}

We evaluate the two mapping outputs, the mechanisms that connect them, and their use in downstream applications.
\begin{itemize}[\IEEEsetlabelwidth{\textbf{RQ4.}}]
  \item[\textbf{RQ1.}] How faithfully does \ours reconstruct buildings and foliage under the available measurements and mask priors?
  \item[\textbf{RQ2.}] How accurately does \ours predict received power under observed and unseen BS deployments, and how does model size grow with area?
  \item[\textbf{RQ3.}] How does each design in \ours contribute to urban reconstruction and cellular signal prediction?
  \item[\textbf{RQ4.}] How effectively does \ours support downstream applications such as cellular deployment planning?
\end{itemize}

\subsection{Experimental Setup}
\label{subsec:eval-setup}

\pg{Dataset Profiles.} We evaluate \ours using six months of crowdsourced signal-strength measurements collected from an operational campus network. The testbed comprises five outdoor scenes with distinct building layouts and vegetation conditions. Together, these scenes span 1,150,444\,m$^2$ and contain 1.488 million GNSS measurements and 374 thousand 5G NR measurements. Fig.~\ref{fig:testbed} shows the scenes and measurement distribution, while Tab.~\ref{tab:dataset-statistics} reports the per-scene profiles.

\pg{Urban Mapping Baselines.} We compare building and canopy reconstruction with the following methods.
\begin{itemize}
  \setlength{\itemsep}{0pt}
  \setlength{\parskip}{0pt}
  \item \textbf{SurfNeHF}~\cite{jia2026surfnehf} reconstructs urban surfaces using neural height fields, trained per tile with GNSS observations.
  \item \textbf{SaRF}~\cite{zhao2024crowdsourced} reconstructs urban geometry using satellitic radiance fields, likewise trained separately per tile with GNSS observations following its local-scene setting.
  \item \textbf{RFDT w/~GNSS}~\cite{chen2026rfdt} performs differentiable inverse rendering. We initialize it using a 3D mesh from OpenStreetMap~\cite{OpenStreetMap} and jointly optimize geometry and channel parameters with GNSS and 5G measurements.
\end{itemize}

\pg{Radio Mapping Baselines.} We compare received-power prediction with the following methods.
\begin{itemize}
  \setlength{\itemsep}{0pt}
  \setlength{\parskip}{0pt}
  \item \textbf{RFDT w/~GNSS} uses the same GNSS and 5G reconstruction setup as in urban mapping to predict cellular received power.
  \item \textbf{MoRE}~\cite{wang2026city} uses mixture-of-experts neural radiance fields over 68 campus cells, each with a 100\,m radius, trained on cellular measurements.
  \item \textbf{GSRF}~\cite{yang2026gsrf} fits complex-valued 3D Gaussians to cellular measurements.
  \item \textbf{PMNet}~\cite{lee2024scalable} uses a U-Net-based neural propagation model. We initialize it from the public pretrained checkpoint and fine-tune it on our cellular measurements.
\end{itemize}

\begin{figure*}[!t]
  \centering
  \newsavebox{\rsrptable}
  \newsavebox{\rsrpcaption}
  \sbox{\rsrptable}{%
    \begin{minipage}{0.68\textwidth}
      \vspace*{-6pt}
\centering
  \colorlet{rankfirst}{heliosorange!34}
  \colorlet{ranksecond}{outgoingred!28}
  \colorlet{rankthird}{nehfblue!27}
    \captionof{table}{\textbf{RSRP Prediction Error.} MAE in dB. Avg. is the unweighted mean. For each row and setting, \colorbox{rankfirst}{first}, \colorbox{ranksecond}{second}, and \colorbox{rankthird}{third} mark the lowest errors.}
    \label{tab:rq2-rsrp-error}
    \begingroup
    \hypersetup{citecolor=white}
    \scriptsize
    \setlength{\tabcolsep}{2.1pt}
    \setlength{\arrayrulewidth}{0.8pt}
    \renewcommand{\arraystretch}{1.18}
    \arrayrulecolor{black}
    \newcommand{\rsrprowline}{%
      \hhline{|-*{5}{>{\arrayrulecolor{black}}|>{\arrayrulecolor{black!45}}-|-}>{\arrayrulecolor{black}}|}%
    }
    \resizebox{\linewidth}{!}{%
    \begin{tabular}{|>{\centering\arraybackslash}m{0.88cm}|*{5}{>{\centering\arraybackslash}m{1.05cm}!{{\color{black!45}\vrule width\arrayrulewidth}}>{\centering\arraybackslash}m{1.05cm}|}}
      \hline
      \rowcolor{black!92}
      &
      \multicolumn{2}{c|}{\textcolor{white}{\textbf{\ours~\textsf{(Ours)}}}} &
      \multicolumn{2}{c|}{\textcolor{white}{\textbf{MoRE}~\cite{wang2026city}}} &
      \multicolumn{2}{c|}{\textcolor{white}{\textbf{RFDT w/~GNSS}~\cite{chen2026rfdt}}} &
      \multicolumn{2}{c|}{\textcolor{white}{\textbf{GSRF}~\cite{yang2026gsrf}}} &
      \multicolumn{2}{c|}{\textcolor{white}{\textbf{PMNet}~\cite{lee2024scalable}}} \\ \cline{2-11}
      \rowcolor{black!92}
      \textcolor{white}{\textbf{Scene}}
      & \multicolumn{1}{c|}{\textcolor{white}{\textbf{Overall}}} & \textcolor{white}{\textbf{Relight}}
      & \multicolumn{1}{c|}{\textcolor{white}{\textbf{Overall}}} & \textcolor{white}{\textbf{Relight}}
      & \multicolumn{1}{c|}{\textcolor{white}{\textbf{Overall}}} & \textcolor{white}{\textbf{Relight}}
      & \multicolumn{1}{c|}{\textcolor{white}{\textbf{Overall}}} & \textcolor{white}{\textbf{Relight}}
      & \multicolumn{1}{c|}{\textcolor{white}{\textbf{Overall}}} & \textcolor{white}{\textbf{Relight}} \\ \hline
      A\&B & \cellcolor{rankthird}4.21 & \cellcolor{rankthird}5.89 & \cellcolor{rankfirst}3.82 & 9.56 & 9.98 & 10.32 & 7.63 & \cellcolor{rankfirst}3.27 & \cellcolor{ranksecond}4.00 & \cellcolor{ranksecond}4.59\\ \rsrprowline
      C & \cellcolor{ranksecond}4.18 & \cellcolor{rankfirst}6.57 & \cellcolor{rankfirst}3.80 & 21.91 & 9.62 & \cellcolor{rankthird}9.13 & 7.67 & \cellcolor{ranksecond}8.60 & \cellcolor{rankthird}4.35 & 12.01\\ \rsrprowline
      D & \cellcolor{rankthird}4.06 & \cellcolor{rankfirst}5.28 & \cellcolor{ranksecond}3.96 & 11.05 & 7.35 & \cellcolor{ranksecond}8.77 & 7.48 & \cellcolor{rankthird}10.54 & \cellcolor{rankfirst}3.47 & 22.18\\ \rsrprowline
      E & \cellcolor{ranksecond}4.04 & \cellcolor{ranksecond}6.08 & \cellcolor{rankfirst}3.68 & 19.88 & 9.33 & \cellcolor{rankfirst}5.18 & 7.15 & \cellcolor{rankthird}6.89 & \cellcolor{rankthird}4.25 & 12.87\\ \rsrprowline
      Avg. & \cellcolor{rankthird}4.12 & \cellcolor{rankfirst}5.95 & \cellcolor{rankfirst}3.82 & 15.60 & 9.07 & \cellcolor{rankthird}8.35 & 7.48 & \cellcolor{ranksecond}7.32 & \cellcolor{ranksecond}4.02 & 12.91\\ \hline
    \end{tabular}%
    }
    \endgroup
    \end{minipage}%
  }
  \sbox{\rsrpcaption}{%
    \begin{minipage}{0.30\textwidth}
      \captionof{figure}{\textbf{RSRP Prediction Errors.} Sample-level MAE and error quartiles.}
      \label{fig:rq2-rsrp-boxplot}
    \end{minipage}%
  }
  \edef\rsrpplotheight{\the\dimexpr\ht\rsrptable+\dp\rsrptable-\ht\rsrpcaption-\dp\rsrpcaption+4pt\relax}
  \begin{minipage}[t]{0.68\textwidth}
    \vspace*{0pt}
    \noindent\usebox{\rsrptable}\par
  \end{minipage}
  \hfill
  \begin{minipage}[t]{0.30\textwidth}
    \vspace*{0pt}
    \centering
    \includegraphics[height=\rsrpplotheight]{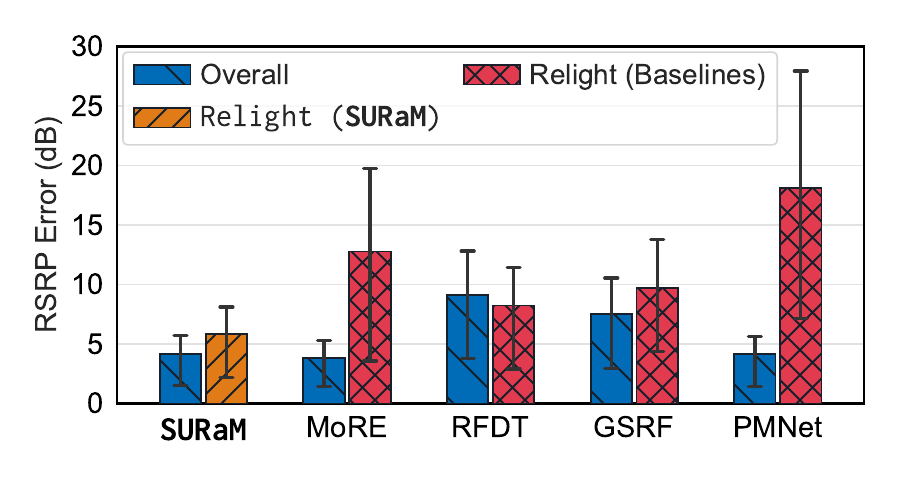}\par\nointerlineskip
    \noindent\usebox{\rsrpcaption}\par
  \end{minipage}
\end{figure*}

\pg{Evaluation Settings.} For standard signal prediction (\textbf{Overall} in Tab.~\ref{tab:rq2-rsrp-error}), we randomly use 80\% of cellular measurements for training and 20\% for testing. For prediction under unseen BSs (\textbf{Relight} in Tab.~\ref{tab:rq2-rsrp-error}), we omit the cellular measurements of 10\% of BSs at distinct physical locations during environment reconstruction. For \ours, an initial calibration stage estimates the parameters of these omitted BSs before environment reconstruction (Sec.~\ref{sec:hybrid-environment}). We then apply those calibrated BS parameters to the reconstructed environment, render their coverage, and compare it with measured RSRP, while retaining GNSS observations for methods that use them.

\subsection{\textbf{RQ1:} Urban Mapping of Buildings and Foliage}
\label{subsec:eval-geom}

We evaluate whether \ours reconstructs both buildings and penetrable foliage using voxel-level balanced accuracy and F1 score.

\pg{Ground Truth.}
We partition each scene into $4\,\text{m}$ voxels and classify a voxel as occupied when its center lies below the surface height. The same 2D masks used during reconstruction define the semantic regions. We independently measure surface heights at multiple locations within each mask using a Bosch GLM~100-25~C laser distance meter with $\pm1.5\text{mm}$ precision to establish ground truth.

\pg{Evaluation Metrics.}
We report balanced accuracy and F1 score. Balanced accuracy is
\begin{equation}
  \mathrm{BA}=\frac{1}{2}\left(\frac{\mathrm{TP}}{\mathrm{TP}+\mathrm{FN}}+\frac{\mathrm{TN}}{\mathrm{TN}+\mathrm{FP}}\right).
\end{equation}
For brevity, we refer to balanced accuracy as accuracy in the reconstruction results. The F1 score is the harmonic mean of precision and recall,
\begin{equation}
  \mathrm{F1} = \frac{2PR}{P+R}, \quad
  P = \frac{\mathrm{TP}}{\mathrm{TP}+\mathrm{FP}}, \quad
  R = \frac{\mathrm{TP}}{\mathrm{TP}+\mathrm{FN}},
\end{equation}
where $P$ and $R$ denote precision and recall for occupied voxels. Higher values indicate better performance.

\pg{Overall Performance.}
Tab.~\ref{tab:geom-metrics} reports 88.72\% all-voxel balanced accuracy and 79.82\% all-voxel F1. Building and tree F1 scores reach 88.89\% and 86.71\%, respectively. Accuracy remains above 84\% and building F1 above 86\% in every scene. Notably, \ours retains an 85.71\% tree F1 in the foliage-rich Scene C, showing that it recovers canopy structure within the supplied horizontal regions. The similar building and tree scores confirm balanced reconstruction of both components.

\begin{figure*}[!t]
  \centering
  \def\radioresultheight{68pt}
  \captionsetup[subfloat]{farskip=0pt}
  \begin{minipage}[t]{0.305\textwidth}
    \vspace*{0pt}
    \centering
    \includegraphics[height=\radioresultheight,trim=4 12 8 25,clip]{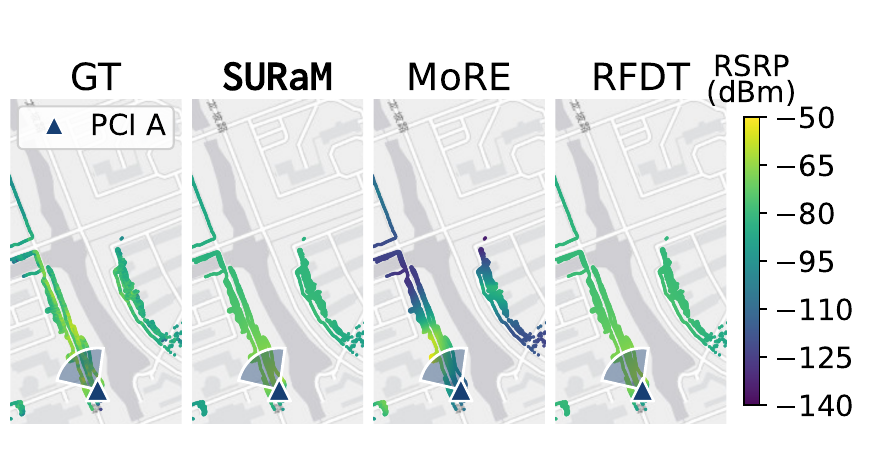}
    \par\vspace{6.5pt}
    \captionof{figure}{\textbf{Relightable Prediction.}}
    \label{fig:rq2-rsrp-heatmap}
  \end{minipage}
  \hfill
  \begin{minipage}[t]{0.348\textwidth}
    \vspace*{0pt}
    \centering
    \subfloat[Scaling Efficiency]{\includegraphics[height=\radioresultheight,keepaspectratio,trim=6 8 6 6,clip]{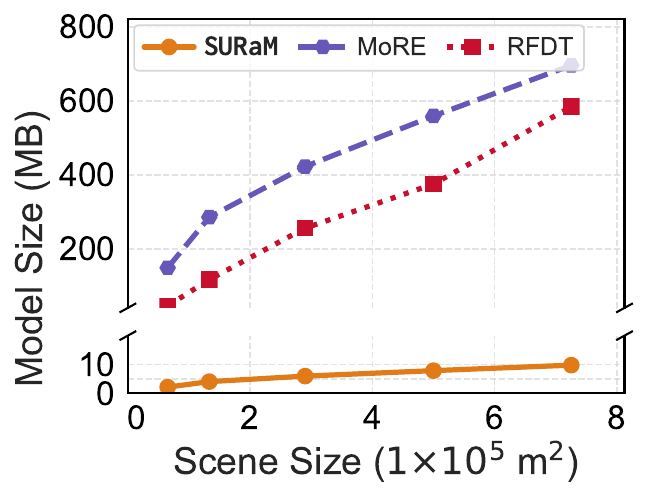}}%
    \hspace{0.1em}%
    \subfloat[Fidelity at Scale]{\includegraphics[height=\radioresultheight,keepaspectratio,trim=15 12 5 0,clip]{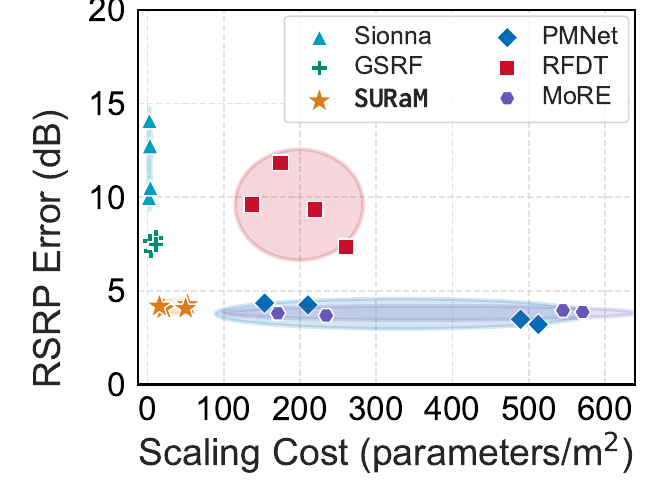}}
    \par
    \captionof{figure}{\textbf{Scaling Efficiency.}}
    \label{fig:scalability}
  \end{minipage}
  \hfill
  \begin{minipage}[t]{0.327\textwidth}
    \vspace*{0pt}
    \centering
    \subfloat[Spatial Error]{\includegraphics[height=\radioresultheight,keepaspectratio,trim=6 9 9 6,clip]{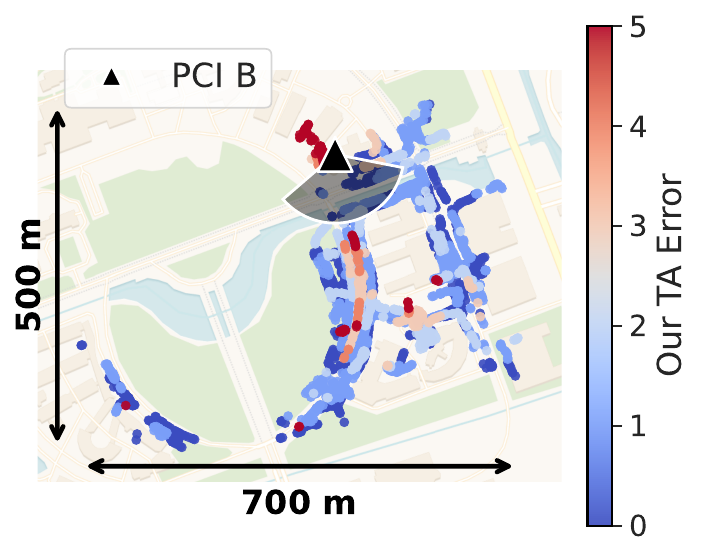}}%
    \hspace{0.1em}%
    \subfloat[Error Distribution]{\includegraphics[height=\radioresultheight,keepaspectratio,trim=6 9 7 6,clip]{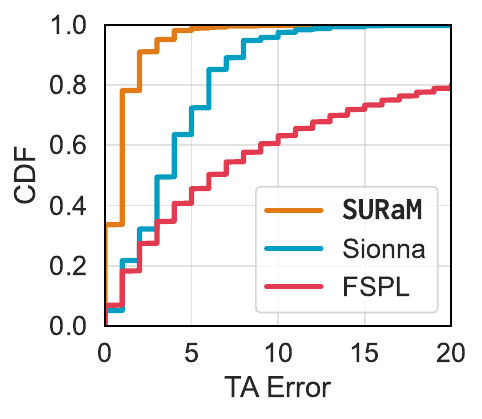}}
    \par
    \captionof{figure}{\textbf{Propagation Path Fidelity.}}
    \label{fig:ta-eval}
    \label{fig:ta-heatmap}
    \label{fig:ta-cdf}
  \end{minipage}
  \Description{}{}
\end{figure*}

\pg{Comparison with Reconstruction Baselines.}
Overall, Fig.~\ref{fig:eval-geom} shows that \ours achieves the highest accuracy in every scene. Specifically, it exceeds SurfNeHF by 8.1 to 19.3 percentage points despite sharing the same height-field model for solid surfaces. This advantage is largest in foliage-rich Scene C because SurfNeHF does not model penetrable vegetation. By comparison, SaRF performs poorly because its unconstrained density field must recover density throughout the 3D volume from noisy outdoor signals. Meanwhile, RFDT w/~GNSS has two limitations. First, its surface mesh cannot model transmission and volumetric attenuation through foliage. Second, its ray tracer focuses on specular reflection paths, which can miss diffuse scattering paths common in outdoor scenes. Consequently, these missing paths reduce reconstruction accuracy even with GNSS supervision. Together, the results show that outdoor reconstruction requires a representation designed for both solid surfaces and penetrable media.

\pg{Surface Manifold Visualization.} Fig.~\ref{fig:eval-geom-library} shows the reconstructed campus geometry. The reconstruction preserves distinct roof and vegetation heights together with sharp building boundaries. Notably, the tallest structures recovered through GNSS supervision retain sharp edges rather than forming a slowly varying and blurred surface. The consistent structure in both bird's-eye and tilted views further shows that these boundaries are not artifacts of a single viewpoint. This qualitative evidence complements the voxel metrics by showing that the recovered geometry remains spatially coherent across a complete scene.

\subsection{\textbf{RQ2:} Radio Mapping and Scaling Efficiency}
\label{subsec:eval-rsrp}

We first evaluate overall prediction and held-out BS relighting using RSRP error, and then assess scaling efficiency through model size and parameter density. Relight evaluates coverage with the source parameters prefitted and the held-out BS observations omitted from the environment fit.

\pg{RSRP Prediction Accuracy.} Tab.~\ref{tab:rq2-rsrp-error} reports mean errors, while Fig.~\ref{fig:rq2-rsrp-boxplot} shows their distributions. \ours achieves a competitive 4.12\,dB Overall error and the lowest average Relight error of 5.95\,dB. It reports the lowest prediction error for unseen BSs in C and D, GSRF in A\&B, and RFDT w/~GNSS in E.
MoRE remains below 4\,dB in every Overall scene group, consistent with its interpolation strength, but reaches 15.60\,dB under Relight~\cite{wang2026city}.
PMNet similarly increases from 4.02\,dB to 12.91\,dB under Relight despite pretrained initialization. RFDT w/~GNSS uses both measurement modalities and is more stable across settings, averaging 9.07\,dB and 8.35\,dB, respectively. GSRF represents propagation patterns with spatial 3D Gaussians and retains relatively strong Relight performance, with a mean error of 7.32\,dB. \ours combines explicit BS states with a representation of both surfaces and foliage, yielding the lowest mean Relight MAE among the evaluated configurations. Fig.~\ref{fig:rq2-rsrp-heatmap} further shows that \ours preserves the measured coverage pattern for a held-out BS.

\pg{Scaling Efficiency.} Fig.~\ref{fig:scalability}(a) shows that \ours grows slowly with scene size, requiring about 10\,MB at $7.3\times10^5$\,m$^2$, compared with 700\,MB for MoRE and 580\,MB for RFDT w/~GNSS. This slow growth is consistent with adding independent tiles rather than expanding a monolithic model.
Fig.~\ref{fig:scalability}(b) further shows the tradeoff between prediction fidelity and scaling efficiency. GSRF uses few parameters but incurs higher prediction errors. Others, such as MoRE and PMNet, achieve lower errors with 5--10$\times$ greater parameter density. In contrast, \ours combines both advantages and occupies the lower-left region with low RSRP error and little scaling cost. Across the evaluated scales, \ours maintains low prediction error while its model size grows slowly with scene area.

\subsection{\textbf{RQ3:} Efficacy of Key Design Components}
\label{subsec:eval-ta}

\label{subsec:eval-material-source}

We evaluate the remaining design through propagation-path validation and controlled ablations of the hybrid representation and GNSS supervision.

\pg{Propagation-Path Fidelity.} We use timing advance (TA) to test the travel lengths of the paths recovered by the renderer. TA supplies no training supervision. We convert the dominant rendered path length into TA units, where one unit represents approximately 39\,m of one-way travel at the measured 30\,kHz subcarrier spacing. Fig.~\ref{fig:ta-eval}(b) shows that approximately 80\% of \ours errors fall within one TA unit. Fig.~\ref{fig:ta-eval}(a) further shows low spatial errors across regions separated by multiple buildings. The comparison with Friis free-space path loss (FSPL)~\cite{friis1946note} shows the benefit of modeling propagation paths beyond direct LOS distance. TA therefore provides independent evidence for path-length consistency at the resolution of the measurements.

\begin{figure}[!t]
  \centering
  \subfloat[RSRP Error]{\includegraphics[height=0.27\linewidth]{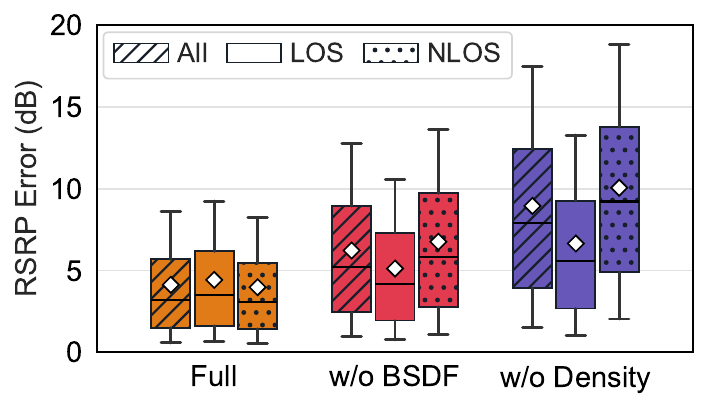}}\hfill
  \subfloat[Reconstruction Accuracy]{\includegraphics[height=0.27\linewidth]{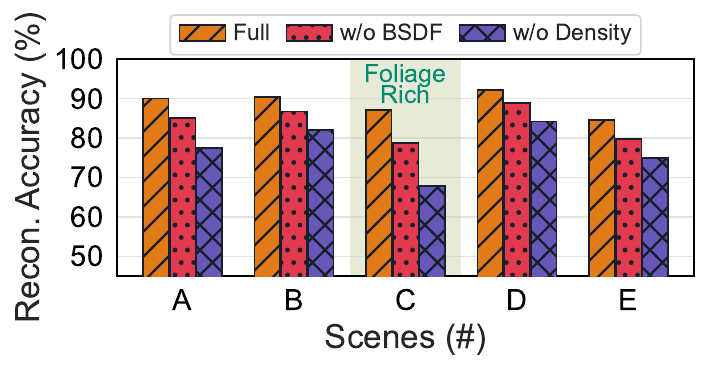}}
  \caption{\textbf{BSDF and Density Ablations.} Removing the BSDF or density field affects (a) RSRP error and (b) scene reconstruction accuracy.}
  \label{fig:neural-material-efficacy}
\end{figure}

\begin{figure*}[!t]
  \centering
  \begin{minipage}[t]{0.49\textwidth}
    \vspace*{0pt}
    \centering
    \subfloat[Deploy. Score over Wall Time]{\includegraphics[height=0.137\paperwidth,keepaspectratio]{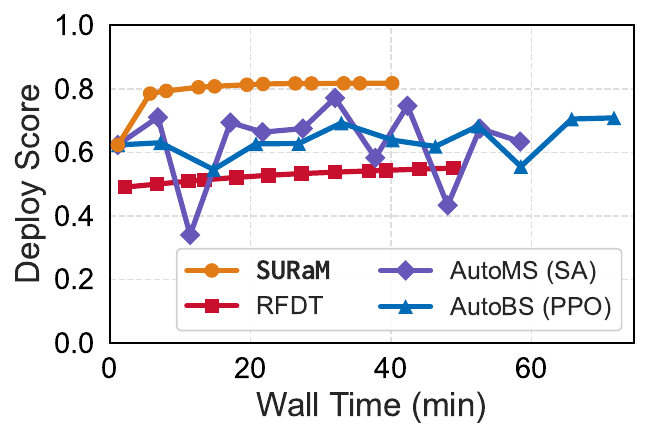}}\hfill
    \subfloat[SINR Improvement]{\includegraphics[height=0.137\paperwidth,keepaspectratio]{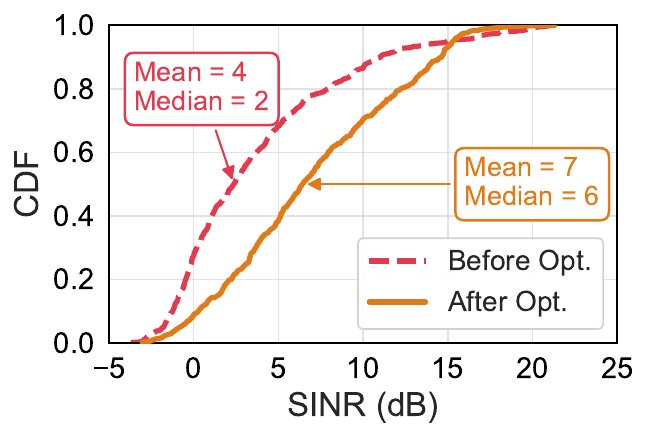}}
    \captionof{figure}{\textbf{Downstream Application I: BS Orientation Optimization.}}
    \label{fig:planning-score-case-one}
  \end{minipage}\hfill
  \begin{minipage}[t]{0.49\textwidth}
    \vspace*{0pt}
    \centering
    \subfloat[Deploy. Score over Wall Time]{\includegraphics[height=0.137\paperwidth,keepaspectratio]{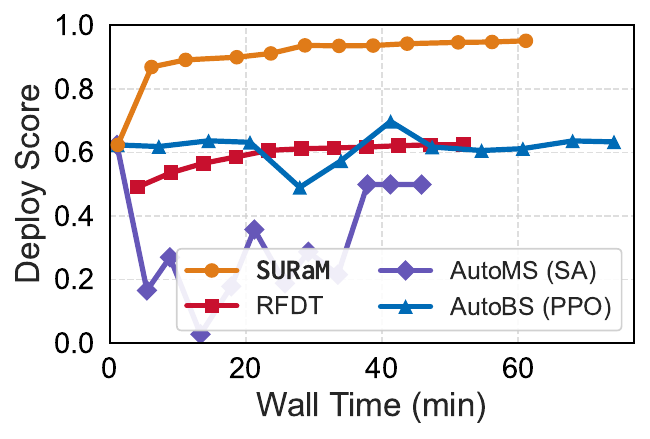}}\hfill
    \subfloat[SINR Improvement]{\includegraphics[height=0.137\paperwidth,keepaspectratio]{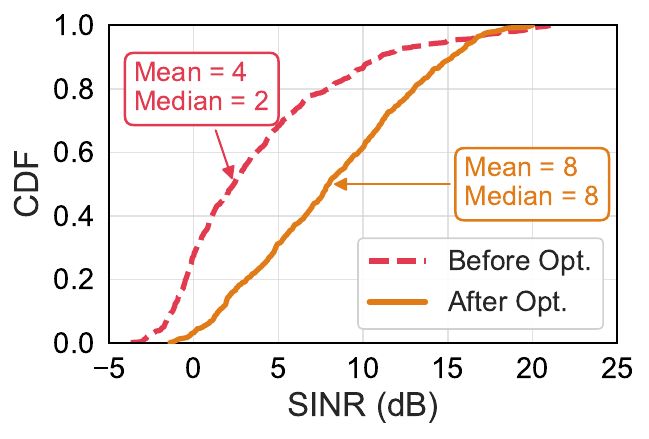}}
    \captionof{figure}{\textbf{Downstream Application II: BS Placement Planning.}}
    \label{fig:planning-score-case-two}
    \label{fig:campus-global-optimization}
  \end{minipage}
\end{figure*}

\pg{Hybrid Material Representation.} Fig.~\ref{fig:neural-material-efficacy}(a) shows that removing the BSDF raises mean RSRP error from about 4.2\,dB to 6.2\,dB, while removing density raises it to about 9.0\,dB. Fig.~\ref{fig:neural-material-efficacy}(b) shows the declines of reconstruction accuracy in every scene, with the largest density-ablation loss in vegetation-rich Scene C. Together, these results establish the complementary roles of surface interaction and volumetric penetration.

\pg{GNSS Supervision.}
Frequency-aware modeling improves both Overall prediction and Relight performance. With GNSS and 5G inputs in both runs, learning frequency-dependent responses reduces the Overall and Relight errors from about 4.7 and 6.7\,dB to 4.2 and 6.1\,dB, respectively. In a separate ablation, removing GNSS supervision from the full model raises these errors to about 8.2 and 9.3\,dB. The larger errors in the cellular-only run show the value of the additional observations GNSS provides beyond the fixed BS deployment.

\subsection{\textbf{RQ4:} Downstream Applications}
\label{sec:downstream-use-cases}

The urban map can supply building and canopy geometry to a downstream ray tracer. We evaluate radio-map reuse through two campus-scale deployment-planning case studies against three planners. The reported scores and SINR distributions are predictions for candidate configurations.

\pg{Planning Baselines.} AutoBS and AutoMS use the frozen \ours environment as their evaluator, while RFDT w/~GNSS retains its own environment and gradients.
\begin{itemize}
  \setlength{\itemsep}{0pt}
  \setlength{\parskip}{0pt}
  \item \textbf{RFDT w/~GNSS}~\cite{chen2026rfdt} directly optimizes BS parameters through fully differentiable ray tracing.
  \item \textbf{AutoBS}~\cite{lee2025autobs} uses proximal policy optimization (PPO) to optimize configurations through repeated radio-map queries.
  \item \textbf{AutoMS}~\cite{ma2024automs} uses simulated annealing (SA) to search BS configurations through repeated radio-map queries.
\end{itemize}

\pg{Planning Setup.} We optimize four co-channel n79 sectors over $N_{\mathrm{UE}}$ randomly sampled outdoor UE locations across the five campus scenes. Every run reuses the same UE locations and starts from the same initialization. All methods share the same objective. First, we measure coverage with the soft reward
\begin{equation}
C = \frac{1}{N_{\mathrm{UE}}}\sum_{i=1}^{N_{\mathrm{UE}}}\operatorname{Sigmoid}\!\left(\frac{\mathrm{RSRP}_{i,s(i)}-\tau_{\mathrm{RSRP}}}{T_{\mathrm{cov}}}\right).
\end{equation}
Here, $\tau_{\mathrm{RSRP}}=-85$\,dBm is the coverage threshold and $T_{\mathrm{cov}}=2$\,dB controls its smoothness.

Second, we penalize weak-signal users through
\begin{equation}
V = \frac{1}{N_{\mathrm{UE}}}\sum_{i=1}^{N_{\mathrm{UE}}}\operatorname{clip}_{[0,1]}\!\left(\frac{\operatorname{ReLU}(\tau_{\mathrm{SINR}}-\mathrm{SINR}_i)}{R_{\mathrm{SINR}}}\right).
\end{equation}
We set the target $\tau_{\mathrm{SINR}}$ to 5\,dB and the penalty range $R_{\mathrm{SINR}}$ to 10\,dB. We further use $\Omega$ to penalize sector loads above a predefined capacity threshold through soft UE association. The final deployment score is
\begin{equation}
S = C-\lambda_{\mathrm{SINR}}V-\lambda_{\mathrm{cap}}\Omega,
\label{eq:deployment-score}
\end{equation}
where $\lambda_{\mathrm{SINR}}=\lambda_{\mathrm{cap}}=0.25$ for the following experiments. Each UE associates with the sector providing the strongest RSRP. Its SINR includes interference from the other co-channel sectors and a $-98$\,dBm noise floor. The propagation environment remains frozen, and only BS parameters are optimized.

\pg{Application I: BS Orientation Optimization.} We optimize the azimuth and elevation of every sector while fixing its location, height, beamwidth, and transmit power. Fig.~\ref{fig:planning-score-case-one} shows that \ours reaches approximately 0.79 within 10 minutes and then converges near 0.82. In comparison, RFDT w/~GNSS improves steadily but stops near 0.55, while AutoBS fluctuates and finishes near 0.71 after approximately 70 minutes. AutoMS occasionally approaches 0.78, and its recorded trajectory repeatedly falls below 0.50, ending at a candidate score near 0.63. Meanwhile, the predicted SINR distribution improves broadly, with the mean increasing from approximately 4\,dB to 7\,dB and the median increasing from approximately 2\,dB to 6\,dB. These predicted gains improve the evaluated configuration without adding sites or transmit power.

\pg{Application II: BS Placement Planning.} We keep the numbers of sites and sectors fixed, while jointly optimizing each site's planar position and each sector's height, direction, beamwidth, and transmit power. Site displacement is limited to 100\,m from initialization and remains within the campus boundary. As shown in Fig.~\ref{fig:planning-score-case-two}, \ours achieves a deployment score above 0.87 within 10 minutes, and the score converges near 0.95. In contrast, RFDT w/~GNSS and AutoBS remain near 0.62 despite longer optimization. The recorded AutoMS trajectory falls close to zero before recovering to about 0.50. After optimization, the predicted mean SINR increases from approximately 4\,dB to 8\,dB, while the median increases from approximately 2\,dB to 8\,dB.

\pg{Planning Efficiency.} Across both applications, the reported results show that \ours reaches higher predicted scores than AutoMS and AutoBS within the first 10 minutes. These three planning strategies use the same frozen environment. The curves record evaluated candidate scores over wall time, with RFDT w/~GNSS evaluated under its own propagation model. The predicted SINRs after optimization also improve across nearly the entire SINR range. Together, the rapid score improvement and the distribution-wide SINR gains demonstrate effective and efficient cellular planning in these case studies.

\section{Conclusion}
\label{sec:conclusion}

We presented \ours, a neural framework combining hybrid modeling of surfaces and foliage, dynamic tiling, and joint reconstruction from smartphone GNSS and cellular signals for simultaneous urban and radio mapping. Across five campus scenes, \ours achieves higher geometry reconstruction accuracy and lower relighting prediction error than SOTA baselines while using substantially fewer parameters per square meter at comparable accuracy. In downstream applications, its gradients rapidly improve predicted deployment scores and SINR. Separating editable BSs from reusable environmental properties enables candidate evaluation over the recovered site without retraining. Together, these capabilities connect faithful environment modeling with practical deployment decisions.

\bibliographystyle{IEEEtran}
\bibliography{ref}
\end{document}